\documentclass[12pt, oneside]{article}
\usepackage{graphicx}
\pdfoutput=1
\usepackage[export]{adjustbox}
\usepackage[paper=a4paper, hmargin=2.6cm, vmargin=2.6cm]{geometry}
\usepackage[T1]{fontenc}
\usepackage[utf8]{inputenc}
\usepackage[lighttt]{lmodern}
\usepackage{setspace}
\usepackage[hang]{footmisc}
\usepackage{titling}
\usepackage{tocloft}
\usepackage{caption}
\usepackage{parskip}
\usepackage{hyperref}
\usepackage{fourier-orns}
\usepackage{booktabs}
\usepackage{shuffle}
\usepackage{amssymb}
\usepackage{tabularx}
\newcolumntype{Y}{>{\hspace{0pt}\raggedright\arraybackslash}X}
\usepackage{amsfonts}
\usepackage{amsmath}
\usepackage{amssymb}
\usepackage{mathrsfs, dsfont, amsthm}
\usepackage{mathtools, nccmath}
\usepackage{bm}
\usepackage{physics}
\allowdisplaybreaks
\numberwithin{equation}{section}

\usepackage{float}
\usepackage{placeins}

\usepackage{booktabs, multirow}

\usepackage[dvipsnames]{xcolor}
\definecolor{dark-red}{rgb}{0.50,0.12,0.12}
\definecolor{mblue}{rgb}{0.13, 0.25, 0.55}
\definecolor{mred}{rgb}{0.70, 0.20, 0.20}
\definecolor{mgray}{rgb}{0.63, 0.63, 0.63}
\definecolor{myWhite}{RGB}{255,255,243}

\newcommand*\justify{%
  \fontdimen2\font=0.4em%
  \fontdimen3\font=0.2em%
  \fontdimen4\font=0.1em%
  \fontdimen7\font=0.1em%
  \hyphenchar\font=-1\relax%
}
\renewcommand{\texttt}[1]{%
  \begingroup
  \ttfamily
\begingroup\lccode`~=`/\lowercase{\endgroup\def~}{/\discretionary{}{}{}}%
\begingroup\lccode`~=`[\lowercase{\endgroup\def~}{[\discretionary{}{}{}}%
\catcode`/=\active\catcode`[=\active
  \justify\scantokens{#1\noexpand}%
  \endgroup
}

\usepackage{hyperref}
\hypersetup{
colorlinks=true,
allcolors=dark-red,
linktoc=page,
pdftitle={MBAnalytica: Analytic Evaluation of Mellin--Barnes Integrals},
pdfauthor={Taushif Ahmed, Sumit Banik, Syed Mehedi Hasan, Andreas Rapakoulias},
pdfdisplaydoctitle=true,
pdfstartview=FitH
}

\usepackage[backend=biber,
            natbib=true,
            style=numeric-comp,
            maxbibnames=9,
            sorting=none,
            url=false,
            date=year,
            doi=false,
            giveninits=true,
            isbn=false,
            bibwarn=true]{biblatex}
\DeclareSourcemap{\maps[datatype=bibtex]{\map{\pertype{article}\step[fieldsource=journal,final]\step[fieldset=bmarkjournal,fieldvalue={1}]}\map{\pertype{article}\step[notfield=bmarkjournal,final]\step[typesource=article,typetarget=misc]}\map{\step[fieldset=isbn,null]\step[fieldset=language,null]}}}

\usepackage{orcidlink}
\definecolor{orcidlogocol}{HTML}{A6CE39}

\usepackage{tikz}
\usetikzlibrary{arrows.meta,positioning,fit,calc,patterns,decorations,decorations.markings,shapes,intersections,quotes,angles}
\usepackage[subrefformat=parens]{subcaption}

\renewcommand{\le}{\leqslant}

\renewcommand{\ge}{\geqslant}

\newcommand{\cmd}[1]{\texttt{\textcolor{mblue}{#1}}}
\usepackage{enumitem}
\setlist[itemize]{leftmargin=1.2em}

\newcommand{\eeqref}[1]{Eq.~\eqref{#1}}
\newcommand{\ttm}[1]{\mbox{\ttfamily #1}}
\newcommand{\tth}[1]{{\ttfamily #1}}

\usepackage{tcolorbox}
\usepackage{colortbl}
\usepackage{listings}
\definecolor{identifiercolor}{rgb}{.4,.6,.56}
\definecolor{stringcolor}{gray}{0.5}
\definecolor{inactivecolor}{rgb}{0.2,0.2,0.2}

\begin{document}
\raggedbottom

\pagenumbering{Alph}
\begin{titlingpage}
    \hfill \texttt{SLAC-PUB-261026}

    \vspace*{1em}
    \onehalfspacing
    \begin{center}
        \textbf{\Huge\texttt{MBAnalytica}}
        \\[0.5em]
        {\large Analytic Evaluation of Mellin--Barnes Integrals}
        \\[0.8em]
    \end{center}
    \singlespacing
    \vspace*{1.5em}
    \begin{center}
        \textbf{Taushif Ahmed,\textsuperscript{1 \orcidlink{0000-0003-0430-4928}} \quad
        Sumit Banik,\textsuperscript{2 \orcidlink{0000-0002-5869-5293}}}
        \\[0.3em]
        \textbf{Syed Mehedi Hasan,\textsuperscript{1 \orcidlink{0000-0003-3257-8176}} \quad
        Andreas Rapakoulias\textsuperscript{1,3 \orcidlink{0000-0001-6269-1677}}}
    \end{center}
    \vspace*{0.5em}
    \begin{center}
        \textsl{
        $^{1}$\ Institute for Theoretical Particle Physics, University of Regensburg,
        \\ 93040 Regensburg, Germany \\[0.5\baselineskip]
        }
        \textsl{
        $^{2}$\ SLAC National Accelerator Laboratory, Stanford University,
        \\ Stanford, CA 94309, USA \\[0.5\baselineskip]
        }
        \textsl{
        $^{3}$\ Department of Physics, Southern Methodist University, \\ Dallas, TX 75275, USA \\[0.5\baselineskip]
        }
        \href{mailto:taushif.ahmed@ur.de}{\small\texttt{taushif.ahmed@ur.de}}, \quad
        \href{mailto:banik@stanford.edu}{\small\texttt{banik@stanford.edu}}, \\
        \href{mailto:syed-mehedi.hasan@ur.de}{\small\texttt{syed-mehedi.hasan@ur.de}}, \quad
        \href{mailto:andreas.rapakoulias@ur.de}{\small\texttt{andreas.rapakoulias@ur.de}}
    \end{center}
    \vspace*{1.5em}

\begin{abstract}
\noindent
We present \texttt{MBAnalytica}, a \textsc{Mathematica} package for the analytic evaluation of Mellin--Barnes (MB) integrals as Laurent expansions in a small parameter $\epsilon$ in terms of multiple polylogarithms (MPLs). MB integrals appear widely in quantum field theory, with applications ranging from Feynman and phase-space integrals to cosmological correlators. Our package evaluates MB integrals by resolving their $\epsilon$-singularities and then using three complementary methods. The first method expands them in $\epsilon$ and converts the coefficients into Euler-type integrals, which are then integrated in terms of MPLs. The second method converts MB integrals into Euler-type integrals before the $\epsilon$-expansion and makes their poles in $\epsilon$ explicit by subtracting the singularities on the boundary of the integration region. The third method first expresses MB integrals as hypergeometric series and then sums these series using symbolic summation tools. We illustrate the use of the package by evaluating hypergeometric functions, angular phase-space integrals, and a Feynman integral with a seven-fold MB representation that contributes to Higgs boson production at N$^4$LO. As an application to cosmological correlators, we present the first closed-form expansions of the double-exchange bispectrum.
\end{abstract}
    \vfill
\end{titlingpage}
\pagenumbering{arabic}

\newpage

\section*{Program summary}
\begingroup
\setstretch{1}
\begin{itemize}[itemsep=0pt]
    \item[$\diamond$] \textit{Program Title:} \texttt{MBAnalytica}, version 1.0
    \item[$\diamond$] \textit{Developer's repository link:} \href{https://github.com/MBAnalytica/MBAnalytica}{\texttt{github.com/MBAnalytica/MBAnalytica}}
    \item[$\diamond$] \textit{Licensing provisions:} GNU General Public License v3
    \item[$\diamond$] \textit{Programming language:} \textsc{Wolfram Mathematica}, version 14.0 or higher
    \item[$\diamond$] \textit{External routines/libraries used:} The method \texttt{SymbolicSum} of \texttt{MBAnalytica} requires \texttt{HarmonicSums}, \texttt{Sigma} and \texttt{EvaluateMultiSums}, which the user needs to obtain separately from the website of the Research Institute for Symbolic Computation (RISC). \texttt{MBAnalytica} also uses \texttt{GiNaC} and \texttt{FLINT}, together with \texttt{MB}, \texttt{MBresolve}, \texttt{barnesroutines}, \texttt{MBConicHulls}, \texttt{PolyLogTools}, \texttt{HPL} and \texttt{HypExp}, which are downloaded during the installation from the pages of their authors, and \texttt{HyperIntica} and \texttt{IntVolFLINT}, an extension of \texttt{HyperFLINT}, which are shipped with the package
    \item[$\diamond$] \textit{Nature of problem:} Mellin--Barnes (MB) integrals are widely used in the analytic and numerical evaluation of multi-loop, multi-scale Feynman integrals and of phase-space integrals, and they arise naturally in the time integrals of cosmological correlators. However, a public tool for their analytic evaluation as a Laurent series in the dimensional regulator, in terms of multiple polylogarithms (MPLs), is still lacking.
    \item[$\diamond$] \textit{Solution method:} After resolving the $\epsilon$-singularities with \texttt{MB} and \texttt{MBresolve}, our package evaluates the resolved MB integrals with three complementary methods. The methods \texttt{ExpandInt} and \texttt{Subtraction} convert these MB integrals into parametric integrals over the unit hypercube, the former after the expansion in $\epsilon$ and the latter before it, and these integrals are integrated with \texttt{PolyLogTools} and the integrators \texttt{IntVolFLINT}, \texttt{HyperFLINT}, \texttt{HyperIntica} and \texttt{IntVol}. The method \texttt{SymbolicSum} uses \texttt{MBConicHulls} to obtain hypergeometric series representations and sums them with \texttt{EvaluateMultiSums}, \texttt{Sigma} and \texttt{HarmonicSums} in terms of MPLs. 
    \item[$\diamond$] \textit{Restrictions:} The current version of the package is restricted to balanced (or degenerate) MB integrals and has been tested on Linux and macOS. MB integrals whose parametric Euler representation is not linearly reducible, or whose series cannot be summed in terms of nested sums, cannot be computed currently.

    \item[$\diamond$] \textit{References:}
    \begin{enumerate}[itemsep=3pt, parsep=0pt, topsep=0.2em]
        \item[$\circ$] \href{http://www.wolfram.com/mathematica/}{\textsc{Wolfram Mathematica}}, proprietary software.
        \item[$\circ$] \href{https://gitlab.com/feynmanintegrals/MB}{\texttt{MB}}, \href{https://gitlab.com/feynmanintegrals/MB}{\texttt{MBresolve}} and \href{https://gitlab.com/feynmanintegrals/MB}{\texttt{barnesroutines}}, publicly available software.
        \item[$\circ$] \href{https://github.com/SumitBanikGit/MBConicHulls}{\texttt{MBConicHulls}}, open-source software (GPL v3).
        \item[$\circ$] \href{https://www3.risc.jku.at/research/combinat/software/EvaluateMultiSums/}{\texttt{EvaluateMultiSums}}~\cite{Schneider:2013uan,Schneider:2013zna}, \href{https://www3.risc.jku.at/research/combinat/software/Sigma/}{\texttt{Sigma}}~\cite{zbMATH05660491,Schneider:2021lfu} and \href{https://risc.jku.at/sw/harmonicsums/}{\texttt{HarmonicSums}}~\cite{Ablinger:2009ovq,Ablinger:2012ufz,Ablinger:2018cja,Ablinger:2016lzr,Ablinger:2014rba,Ablinger:2013eba,Ablinger:2015gdg,Ablinger:2018pwq,Ablinger:2019mkx,Ablinger:2013cf,Ablinger:2014bra,Ablinger:2011te,Blumlein:1998if,Blumlein:2003gb,Blumlein:2009ta,Remiddi:1999ew,Vermaseren:1998uu}, encoded \textsc{Mathematica} packages of the Computer Algebra and Applications group of RISC.
        \item[$\circ$] \href{https://gitlab.com/pltteam/plt}{\texttt{PolyLogTools}}, \href{https://www.physik.uzh.ch/data/HPL/}{\texttt{HPL}}~\cite{Maitre:2005uu,Maitre:2007kp} and \href{https://www.physik.uzh.ch/data/HypExp/}{\texttt{HypExp}}~\cite{Huber:2005yg,Huber:2007dx}, publicly available software.
        \item[$\circ$] \href{https://github.com/SubTropica/SubTropica}{\texttt{HyperFLINT}} and \href{https://github.com/SubTropica/SubTropica}{\texttt{HyperIntica}} of \href{https://github.com/SubTropica/SubTropica}{\texttt{SubTropica}}~\cite{Giroux:2026tgd} (MIT license), \href{https://www.ginac.de/}{\texttt{GiNaC}} and \href{https://flintlib.org/}{\texttt{FLINT}}, open-source software.
    \end{enumerate}
\end{itemize}
\endgroup

\newpage
\tableofcontents
\raggedbottom
\setcounter{page}{2}

\newpage
\section{Introduction}\label{sec:Introduction}

Mellin--Barnes (MB) integrals~\cite{Smirnov:2012gma,Dubovyk:2022obc} are contour integrals over ratios of products of Euler Gamma functions. MB integrals appear in a wide range of problems in physics and mathematics. For example, in perturbative quantum field theory, they play an important role in the evaluation of multi-loop, multi-scale Feynman integrals~\cite{Smirnov:2012gma,Weinzierl:2022eaz,Dubovyk:2022obc}, both analytically and numerically. In the MB approach, a scalar Feynman integral is first converted into an MB representation using automated tools such as \texttt{AMBRE}~\cite{Gluza:2007rt} and \texttt{MBcreate}~\cite{Belitsky:2022gba}, and this representation is then used to resolve the singularities in $\epsilon$~\cite{Czakon:2005rk,Smirnov:2009up}, to derive series and special-function representations~\cite{Ochman:2015fho,Ananthanarayan:2020fhl}, to perform numerical integration~\cite{Usovitsch:2018shx}, to count master integrals in some cases~\cite{Kalmykov:2016lxx} and to derive systems of differential equations~\cite{Kalmykov:2012rr} without relying on integration-by-parts identities. In this way, MB integrals have been applied to many computations, from the two-loop box integrals in the planar~\cite{Smirnov:1999gc} and non-planar~\cite{Tausk:1999vh} cases and the massive two-loop corrections to Bhabha scattering~\cite{Czakon:2005gi} to the gluon-fusion Higgs boson cross-section at N$^3$LO~\cite{Anastasiou:2014lda,Anastasiou:2015vya,Anastasiou:2016cez}, the complete two-loop electroweak corrections to the $Z$-boson production and decay~\cite{Dubovyk:2018rlg}, the NNLO corrections to Bhabha scattering~\cite{Banerjee:2021mty} and the two-loop electroweak corrections to Higgs boson pair production~\cite{Davies:2022ram,Davies:2023npk,Zhang:2024fcu,Davies:2025wke}, among others.

\hspace{1cm} MB integrals remain very useful where other methods, such as the differential equation approach~\cite{Kotikov:1990kg,Gehrmann:1999as,Henn:2013pwa}, are not directly applicable, for example for single-scale integrals, for individual regions obtained from the method of regions~\cite{Beneke:1997zp,Pak:2010pt,Ananthanarayan:2018tog,Jantzen:2012mw,Smirnov:2021dkb}, for the boundary conditions of differential equations, and for numerical integration~\cite{Usovitsch:2018shx} when the MB representation has a lower dimension than the Feynman parameterisation. MB integrals also appear beyond multi-loop Feynman integrals, for example in low-energy precision physics~\cite{Charles:2017snx,Ananthanarayan:2017qmx}, in the computation of angular and phase-space integrals~\cite{Schellekens:1981kq,vanNeerven:1985xr,Beenakker:1988bq,Somogyi:2011ir,Lyubovitskij:2021ges,Ahmed:2024pxr,Wunder:2024btq,Smirnov:2024pbj,Haug:2024yfi,Salvatori:2024nva,Ahmed:2025yrx,Haug:2025sre,Ahmed:2026sho} and in solid-angle formulae~\cite{Friot:2014ufa} of detector physics. Moreover, they are used to study formal properties of quantum field theory, such as conformal Feynman integrals and their link with Yangian symmetries~\cite{Ananthanarayan:2020ncn,Loebbert:2019vcj,Levkovich-Maslyuk:2024zdy}, Feynman integrals as $A$-hypergeometric functions~\cite{delaCruz:2019skx}, Mellin amplitudes in de Sitter space~\cite{Sleight:2019mgd,Sleight:2020obc,Sleight:2021plv,Choudhury:2025pzp} and heat-kernel expansions~\cite{Barvinsky:2025pjh}, and they appear in the method of brackets~\cite{Gonzalez:2021vqh} for definite integrals. They also arise naturally in cosmology, where the MB representation of the mode functions of massive fields~\cite{Sleight:2019mgd,Sleight:2019hfp} and the partial Mellin--Barnes representation~\cite{Qin:2022lva,Qin:2022fbv,Qin:2023ejc,Xianyu:2023ytd,Aoki:2024uyi} prove to be an efficient approach for handling the time integrals of cosmological correlators, and in Section~\ref{subsec:app-cosmo} we construct MB representations of such time integrals for tree graphs.

\hspace{1cm} In most of these applications, one is interested in the Laurent expansion of an MB integral in the dimensional regulator $\epsilon$. Its first step, the resolution of the singularities in $\epsilon$ by analytic continuation, is automated by \texttt{MB}~\cite{Czakon:2005rk} and \texttt{MBresolve}~\cite{Smirnov:2009up}, and the resulting MB integrals can then be integrated numerically~\cite{Czakon:2005rk,Usovitsch:2018shx} or evaluated analytically. For the analytic evaluation, there are two complementary strategies.
The first strategy derives hypergeometric series representations by closing the integration contours and summing up the residues. Geometric approaches based on conic hulls~\cite{Ananthanarayan:2020fhl,Banik:2022bmk} and triangulations~\cite{Banik:2023rrz} provide a systematic and non-iterative framework for deriving these series. They are implemented in the public \textsc{Mathematica} package \texttt{MBConicHulls}, which has recently been extended to MB integrals with polygamma functions~\cite{Banik:2025kwa}, including those with straight contours~\cite{Banik:2022bmk} that arise after the resolution of the singularities in $\epsilon$, while \texttt{MBsums}~\cite{Ochman:2015fho} implements an iterative approach. Such series representations are useful in the theory of hypergeometric functions, particularly for deriving transformation formulae and analytic continuations. For precision calculations, however, they are often less practical, since they usually converge only in restricted regions of argument space, and evaluating them beyond these regions requires analytic continuation.

\hspace{1cm} The second strategy aims at a direct evaluation in closed form, most commonly in terms of multiple polylogarithms (MPLs)~\cite{Goncharov:1998kja}, which can be evaluated numerically to very high precision~\cite{Bauer:2000cp,Vollinga:2004sn,Naterop:2019xaf,Wang:2021imw} and form the basis of most modern multi-loop calculations. For Feynman-parametric integrals, such results are obtained with the method of hyperlogarithms~\cite{Brown:2008um}, which is implemented in \texttt{HyperInt}~\cite{Panzer:2014caa} and more recently in \texttt{SubTropica}~\cite{Giroux:2026tgd} and applies to linearly reducible integrals. For MB integrals, however, the evaluation in terms of MPLs is more involved. Although a balanced MB integral can be converted into an Euler-type parametric integral, the expansion coefficients contain polygamma functions, and the integration variables can appear non-linearly, so that a naive iterated integration is not possible. In~\cite{Ahmed:2024pxr}, some of us proposed a method along these lines and applied it to angular phase-space integrals, and in~\cite{Ahmed:2025yrx} it was extended to six- and seven-fold MB integrals. However, to our knowledge, an automated and systematic evaluation of MB integrals in terms of MPLs is still lacking.

\hspace{1cm} The key observation of this work is that, for \emph{balanced} MB integrals, both strategies provide complementary ways of obtaining results in terms of MPLs. A balanced integral can be converted into an Euler-type integral over the unit hypercube~\cite{Anastasiou:2013srw,Ahmed:2024pxr}, which can be integrated in terms of MPLs whenever it is linearly reducible, while its series representations can be summed in terms of nested sums whenever the symbolic summation algorithms~\cite{Schneider:2013zna,Schneider:2014wnh,Ablinger:2011te} find such solutions. However, neither of these conditions is guaranteed for any balanced MB integrals, as the balanced MB representation of the complete elliptic integral ${}_2F_1(\frac12,\frac12;1;x)=\frac2\pi K(\sqrt x)$~\cite[Eqs.~15.6.6 and 19.5.1]{NIST:DLMF} shows.

\hspace{1cm} Motivated by these applications and building on this observation, we present \texttt{MBAnalytica}, a public \textsc{Mathematica}~\cite{Mathematica} package for the analytic evaluation of multifold MB integrals. Given an MB integrand that depends on the dimensional regulator $\epsilon$, the package computes the coefficients of its Laurent expansion in $\epsilon$ in terms of MPLs. The technical core of the package consists of three complementary methods. In each case, the singularities in $\epsilon$ are first resolved with \texttt{MB}~\cite{Tausk:1999vh,Czakon:2005rk} and \texttt{MBresolve}~\cite{Smirnov:2009up}, which yields a finite sum of resolved MB integrals with straight contours, and the three methods then evaluate these integrals as follows.
\begin{enumerate}[itemsep=2pt, parsep=0pt, topsep=0.3em]
\item \texttt{ExpandInt} expands the integrand in $\epsilon$ and converts the coefficients, which may contain polygamma functions~\cite{Banik:2025kwa}, into Euler-type integrals over the unit hypercube. These integrals are integrated in terms of MPLs with \texttt{PolyLogTools}~\cite{Duhr:2019tlz}
and with our integrators \texttt{IntVolFLINT}, an
extension of \texttt{HyperFLINT}~\cite{Giroux:2026tgd}, and \texttt{IntVol}.
\item \texttt{Subtraction} converts the MB integrals into Euler-type integrals with $\epsilon$ kept symbolic, subtracts their singularities on the boundary of the integration region and only then expands them in $\epsilon$, after which the coefficient integrals are integrated in terms of MPLs with the same integrators as in \texttt{ExpandInt}.
\item \texttt{SymbolicSum} derives the series representations of the coefficient integrals with \texttt{MBConicHulls} and sums them up in terms of nested sums with \texttt{EvaluateMultiSums}~\cite{Schneider:2013zna,Schneider:2013uan}, \texttt{Sigma}~\cite{zbMATH05660491,Schneider:2021lfu,Schneider:2014wnh} and \texttt{HarmonicSums}~\cite{Ablinger:2009ovq,Ablinger:2012ufz,Ablinger:2018cja,Ablinger:2016lzr,Ablinger:2014rba,Ablinger:2013eba,Ablinger:2015gdg,Ablinger:2018pwq,Ablinger:2019mkx,Ablinger:2013cf,Ablinger:2014bra,Ablinger:2011te,Blumlein:1998if,Blumlein:2003gb,Blumlein:2009ta,Remiddi:1999ew,Vermaseren:1998uu}, and then rewrites these nested sums in terms of MPLs.
\end{enumerate}
Since the three methods have different ranges of applicability, together they extend the class of integrals the package can handle and provide independent cross-checks wherever two or more of them apply. The algorithms of the integration methods will be discussed in more detail in a companion paper~\cite{Ahmed:2026theory}, while the present paper describes the package and illustrates its use for practical applications, starting with hypergeometric functions. The Gauss function, the generalised hypergeometric functions ${}_pF_{p-1}$, the Appell functions $F_1$ to $F_4$ and their analogues in three variables are the simplest balanced MB integrals, with one fold per variable, and their expansions around integer parameters are known, for one variable from \texttt{HypExp}~\cite{Huber:2005yg,Huber:2007dx}, and for several variables from \texttt{MultiHypExp}~\cite{Bera:2022ecn,Bera:2023pyz}. We reproduce these expansions from their MB representations using our package, except for those of the Appell function $F_4$. We also reproduce the published expansions of angular phase-space integrals~\cite{Ahmed:2024pxr,Ahmed:2025yrx}, at the orders listed in Section~\ref{subsec:app-angular}, and evaluate a seven-fold MB master integral that contributes to Higgs boson production at N$^4$LO~\cite{Banik:2026zsf}.

\hspace{1cm} We also show applications to cosmology by developing modules that derive and integrate the MB representations of the time integrals of tree-level correlators and wavefunction coefficients. In particular, the package reproduces the wavefunction coefficients of conformally coupled scalars in power-law Friedmann--Robertson--Walker (FRW) cosmologies~\cite{Arkani-Hamed:2017fdk,Arkani-Hamed:2023kig}, and their symbols contain exactly the letters predicted by kinematic flow~\cite{Arkani-Hamed:2023bsv,Arkani-Hamed:2023kig} at the orders we have checked. The package also evaluates the exchange of a massive scalar in de Sitter space~\cite{Gasparotto:2024bku} by expanding around the conformally coupled mass. Combined with the cutting rule of~\cite{McCune:2026vqb} for in-in correlators, it yields, to our knowledge for the first time, the expansions in terms of MPLs of the inflationary bispectrum generated by the double exchange of a massive scalar field~\cite{Aoki:2024uyi}, around the conformally coupled and massless limits. We have also used this package to obtain first closed forms of the triple-exchange bispectrum~\cite{Ahmed:2026qtc} and the trispectrum~\cite{Ahmed:2026zuy} of quasi-single-field inflation.

\hspace{1cm} The remainder of the paper is organised as follows. In Section~\ref{sec:nfoldMB}, we review the structure of $N$-fold MB integrals and fix our notation. In Sections~\ref{sec:symbolicintegration} and~\ref{sec:symbolicsummation}, we outline the symbolic-integration and symbolic-summation methods, respectively. In Section~\ref{sec:manual}, we present the installation of the package, its main command and its options, along with a worked example. In Section~\ref{sec:Applications}, we apply the package to hypergeometric functions of up to three variables, to angular phase-space integrals, to a seven-fold MB integral of Higgs boson production at N$^4$LO and to cosmological correlators. We conclude in Section~\ref{sec:Conclusion} with a discussion of possible extensions, and Appendix~\ref{app:functions} documents additional package commands and global variables.

\section{\texorpdfstring{$N$}{N}-fold Mellin--Barnes Integrals}
\label{sec:nfoldMB}

This section contains a brief, self-contained introduction to the class of MB integrals handled by \texttt{MBAnalytica} and fixes the notation used throughout the paper. A more comprehensive treatment of MB integrals can be found in the books~\cite{Smirnov:2012gma,Weinzierl:2022eaz} and in the primer~\cite{Dubovyk:2022obc} on their applications in particle physics. We consider $N$-fold MB integrals of the form
\begin{align}
I(x_1,\ldots,x_N)
=
\int_{c_1-i\infty}^{c_1+i\infty}
\frac{\mathrm d z_1}{2\pi i}
\cdots
\int_{c_N-i\infty}^{c_N+i\infty}
\frac{\mathrm d z_N}{2\pi i}\,
\frac{
\prod_{i=1}^{k}
\Gamma^{a_i}\!\bigl(s_i(z)\bigr)
}{
\prod_{j=1}^{l}
\Gamma^{b_j}\!\bigl(t_j(z)\bigr)
}
x_1^{z_1}\cdots x_N^{z_N},
\label{eq:MBgeneral}
\end{align}
where $z=(z_1,\ldots,z_N)$, the exponents $a_i$ and $b_j$ are positive integers, and the arguments of the Gamma functions are linear forms in the integration variables,
\begin{align}
s_i(z)=\sum_{m=1}^{N} e_{im}z_m+f_i,
\qquad
t_j(z)=\sum_{m=1}^{N} g_{jm}z_m+h_j.
\end{align}
The integration contours are chosen such that the poles with a $\Gamma(\ldots+z_i)$ dependence, the left poles, lie to the left of the contour, and the poles with a $\Gamma(\ldots-z_i)$ dependence, the right poles, lie to the right of it.
For dimensionally regulated Feynman integrals, the parameters $f_i$ and $h_j$ generally depend on the dimensional regulator $\epsilon=(4-D)/2$. In practice, one is interested in their Laurent series in $\epsilon$ around $\epsilon=0$. Before the expansion, the singularities in $\epsilon$ have to be resolved, that is, the integral has to be written as a sum of MB integrals whose integrands can be expanded in $\epsilon$ under the integral sign. This procedure consists of taking residues and shifting contours, and it follows one of two main strategies~\cite{Smirnov:2012gma,Smirnov:2009up}, referred to as strategies A and B in the literature.
\begin{itemize}
\item In \textit{Strategy A}~\cite{Smirnov:1999gc}, one identifies the key Gamma functions that generate the poles in $\epsilon$ and then takes residues and shifts contours, beginning with the first poles of these key Gamma functions, until the integrands can be expanded in $\epsilon$.
\item In \textit{Strategy B}~\cite{Tausk:1999vh}, one chooses a value of $\epsilon$ and straight contours such that the real parts of the arguments of all Gamma functions in the numerator are positive, keeps the contours fixed and lets $\epsilon\to0$, and whenever the real part of the argument of a Gamma function vanishes, one crosses this pole and adds its residue.
\end{itemize}
In both cases, the residues have one fewer integration and are treated the same way as the initial integral. As a result, the original MB representation is transformed into a finite linear combination of MB integrals whose contours remain valid at $\epsilon=0$. The resolution of the singularities in $\epsilon$ is automated in \texttt{MB}~\cite{Czakon:2005rk}, which implements Strategy B, and in \texttt{MBresolve}~\cite{Smirnov:2009up}, which implements a modified Strategy A.

\hspace{1cm} After the resolution of the singularities, the integrands can be expanded in $\epsilon$ under the integral sign, and the coefficients of the expansion are again MB integrals, which can contain polygamma functions~\cite{Banik:2025kwa}, since the derivatives with respect to $\epsilon$ act on Gamma functions whose arguments depend on the MB variables. The \texttt{Subtraction} method of Section~\ref{subsec:subtraction}, however, performs this expansion only after the conversion described in Section~\ref{subsec:conversion}. In practical multi-loop applications, the MB representations of Feynman integrals belong to the class of \textit{balanced}~\cite{Anastasiou:2013srw} (or degenerate~\cite{Ananthanarayan:2020fhl}) MB integrals. An MB representation of the form~\eqref{eq:MBgeneral} is called balanced with respect to an integration variable $z_m$ if
\begin{align}
\sum_{i=1}^{k}a_i\,e_{im}
=
\sum_{j=1}^{l}b_j\,g_{jm} ,
\end{align}
that is, if the coefficients of $z_m$ in the arguments of the Gamma functions, weighted with their powers, have the same sum in the numerator and in the denominator. An MB integral is called balanced if this condition holds for each integration variable individually. Such integrals form the class of integrals handled by \texttt{MBAnalytica}.

\begin{figure}[!htb]
\centering
\begin{tikzpicture}[
  every node/.style={font=\small},
  box/.style={draw, rounded corners, align=flush center, inner sep=4pt, fill=white},
  one/.style={box, text width=42mm},
  head/.style={one, fill=blue!6},
  two/.style={box, text width=92mm, fill=gray!8},
  hub/.style={box, text width=142mm, fill=gray!8},
  arr/.style={-{Latex[length=2mm]}, thick}]
\node[hub] (in) at (0,0)
  {\textbf{Input}\\ an MB integral and the required expansion order in $\epsilon$};
\node[hub, below=5mm of in] (res)
  {\textbf{Analytic continuation} (\ttm{MB}, \ttm{MBresolve})\\ MB integrals with straight contours};
\node[two, anchor=north] (exp) at ($(res.south)+(-25mm,-9mm)$)
  {\textbf{Expansion in $\epsilon$}\\ with the Barnes lemmas where they apply};
\node[head, anchor=north] (s1) at ($(res.south)+(50mm,-9mm)$)
  {\textbf{Subtraction}\\ $\epsilon$ kept symbolic};
\path let \p1=(exp.south), \p2=(s1.south) in coordinate (rowB) at (0,{min(\y1,\y2)-6mm});
\node[head, anchor=north] (r1) at ($(rowB)+(-50mm,0)$)
  {\textbf{SymbolicSum}\\ series of residues (\ttm{MBConicHulls})};
\node[head, anchor=north] (h1) at (rowB)
  {\textbf{ExpandInt}\\ Euler-type integrals over $[0,1]^n$};
\node[one, anchor=north] (s2) at ($(rowB)+(50mm,0)$)
  {Euler-type integrals with the singularities on the boundary subtracted, then expanded in $\epsilon$};
\node[one, below=6mm of r1] (r2)
  {nested sums};
\path let \p1=(r2.south), \p2=(s2.south) in coordinate (rowD) at (0,{min(\y1,\y2)-6mm});
\node[one, anchor=north] (r3) at ($(rowD)+(-50mm,0)$)
  {symbolic summation (\ttm{EvaluateMultiSums}, \ttm{Sigma}, \ttm{HarmonicSums})};
\node[two, anchor=north] (int) at ($(rowD)+(25mm,0)$)
  {\textbf{Integration into MPLs}, one variable at a time\\ (\ttm{PolyLogTools}, \ttm{IntVolFLINT}, \ttm{HyperFLINT}, \ttm{HyperIntica}, \ttm{IntVol})};
\path let \p1=(r3.south), \p2=(int.south) in coordinate (rowE) at (0,{min(\y1,\y2)-8mm});
\node[hub, anchor=north] (out) at (rowE)
  {\textbf{Output}\\ the evaluated Laurent coefficients in terms of MPLs};
\draw[arr] (in) -- (res);
\draw[arr] (res.south) -- ++(0,-4.5mm) -| (exp.north);
\draw[arr] (res.south) -- ++(0,-4.5mm) -| (s1.north);
\draw[arr] (exp.south -| r1.north) -- (r1.north);
\draw[arr] (exp.south -| h1.north) -- (h1.north);
\draw[arr] (s1) -- (s2);
\draw[arr] (r1) -- (r2);
\draw[arr] (r2) -- (r3);
\draw[arr] (h1.south) -- (h1.south |- int.north);
\draw[arr] (s2.south) -- (s2.south |- int.north);
\draw[arr] (r3.south) -- (r3.south |- out.north);
\draw[arr] (int.south) -- (int.south |- out.north);
\end{tikzpicture}
\caption{The workflow of \cmd{MBEvaluate[]}, with one column for each of the three methods.}
\label{fig:routes}
\end{figure}
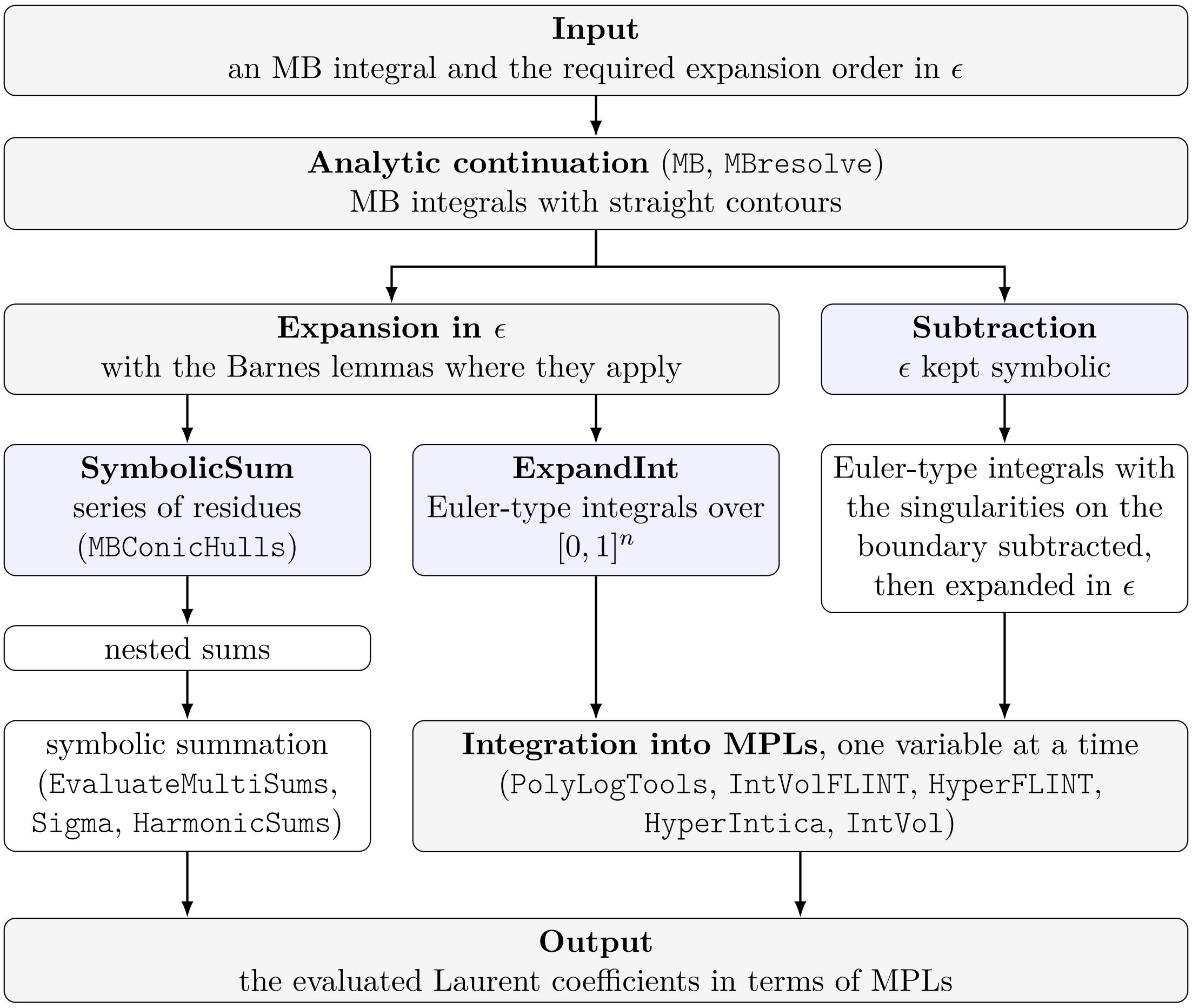

\hspace{1cm} Figure~\ref{fig:routes} shows how the three methods of \texttt{MBAnalytica} evaluate the coefficient MB integrals of the $\epsilon$-expansion in terms of MPLs. The methods \texttt{SymbolicSum} and \texttt{ExpandInt} expand these integrals in $\epsilon$ before evaluating them, whereas \texttt{Subtraction} keeps $\epsilon$ symbolic until the poles have been isolated. The two integration methods, \texttt{ExpandInt} and \texttt{Subtraction}, use the same integrators for the integration in terms of MPLs. We outline the three methods in the following two sections and refer the reader to the companion paper~\cite{Ahmed:2026theory} for details about the derivation of the integration methods.

\section{Symbolic Integration (\texorpdfstring{\tth{ExpandInt}}{ExpandInt} and \texorpdfstring{\tth{Subtraction}}{Subtraction})}
\label{sec:symbolicintegration}

In this section, we outline the two methods in \texttt{MBAnalytica} for evaluating MB integrals via symbolic integration: \texttt{ExpandInt} and \texttt{Subtraction}. Both methods are based on two elementary facts, namely that a Beta function is an integral over the unit interval and that the MB integral of a power along a contour parallel to the imaginary axis is, for positive real $A$, the distribution $\int{\mathrm dz}\,A^{z}={2\pi i}\,\delta(1-A)$. Therefore, once all Gamma functions of a balanced integrand have been absorbed into Beta functions, the MB integrations are performed by these delta functions, and the integral becomes a real integral over the unit hypercube,
\begin{equation}
\text{MB integral}
\;\longrightarrow\;
\text{Euler integral on }[0,1]^n
\;\longrightarrow\;
\text{MPLs}.
\label{eq:integrationidea}
\end{equation}
The two methods share both steps of \eeqref{eq:integrationidea} and differ in the stage at which the Laurent expansion in $\epsilon$ is performed, as shown in the middle and right columns of Figure~\ref{fig:routes}. We first describe the two steps that the methods have in common and then each of the two methods in turn.

\subsection{From Mellin--Barnes to Euler Integrals}
\label{subsec:conversion}

The first step of \eeqref{eq:integrationidea} is a finite sequence of identities, which either leads to an Euler integral or reports a failure to the user. It requires a balanced integrand, straight contours and positive kinematic variables, and the companion paper~\cite{Ahmed:2026theory} discusses its derivation and scope. To begin with, the polygamma functions generated by the $\epsilon$-expansion are written as limits of ratios of Gamma functions, so that the integrand is again a ratio of Gamma functions. Next, the arguments are shifted until they have a positive real part on the contour, and the Gamma functions are grouped into Beta functions, each of which is replaced by its Euler integral,
\begin{align}
B(a,b)
=
\frac{\Gamma(a)\,\Gamma(b)}{\Gamma(a+b)}
=
\int_0^1 t^{a-1}(1-t)^{b-1}\,\mathrm d t,
\qquad
\operatorname{Re}a,\ \operatorname{Re}b>0 .
\label{eq:betaeuler}
\end{align}
After this replacement, the MB variables appear only in the exponents of the parameters $t$ and the kinematic variables, and each MB integration produces a delta function that removes one of the parameters. The result is a real integral over the unit hypercube, whose integrand is a product of powers of polynomials in the remaining parameters. A successful conversion does not by itself imply that the Euler integral can be integrated in terms of MPLs.

\subsection{Integration in Terms of Multiple Polylogarithms}
\label{subsec:hyperlogint}

In both methods, the integrators receive the same kind of input, namely coefficient
integrals over the unit hypercube $[0,1]^n$, which we call \emph{coefficient cubes}
in what follows and which do not depend on $\epsilon$. The numerical
coefficients of their integrands are exact, and the kinematic variables are kept
symbolic. The integrators integrate out the parameters one at a time, and the
results are expressed in terms of MPLs~\cite{Goncharov:1998kja}, defined
by
\begin{align}
G(a_1,\ldots,a_n;z)
=\int_0^z\frac{\mathrm d t}{t-a_1}\,G(a_2,\ldots,a_n;t),
\qquad G(;z)=1,
\label{eq:MPL}
\end{align}
with $G(\vec 0_n;z)=\ln^n z/n!$ and
$G(\vec 0_{n-1},1;z)=-\mathrm{Li}_n(z)$. All integrators perform the same three steps for each
integration variable $x$. First, the MPLs are rewritten in a fibration basis~\cite{Duhr:2019tlz,Panzer:2014caa}, in which $x$ appears only
as their argument. Second, the integrand is integrated by partial fractions and by parts, where the primitive
$\int\mathrm dx\,G(\vec a;x)/(x-b)=G(b,\vec a;x)$ adds a letter and thus raises the weight by one. Finally,
the result is evaluated at $x=1$ and $x=0$, where the divergent logarithms at the endpoints are separated by
shuffle regularisation~\cite{Panzer:2015ida,Duhr:2014woa} and cancel between terms. After the last integration, only MPLs of the
kinematic variables and constants such as multiple zeta values remain. These steps require an
order of integration in which the polynomials in the denominators factorise into linear factors in the next variable at every
step. An integrand is called \emph{linearly reducible}~\cite{Brown:2009ta,Panzer:2014caa} if such an order exists, and when no such order exists in the original
variables, a suitable change of variables, for instance one that rationalises the square roots in the letters,
can lead to one.

\hspace{1cm} \texttt{MBAnalytica} carries out these steps with several integrators. A core routine based on the functions
\texttt{ToFibrationBasis} and \texttt{GIntegrate} of \texttt{PolyLogTools}~\cite{Duhr:2019tlz} is fast for simple cubes.
\texttt{IntVol}, which originates from the angular integrals of~\cite{Ahmed:2024pxr,Ahmed:2025yrx}, uses the same
functions, tries more orders of integration and can also handle letters that arise from the roots of quadratic
denominators. \texttt{HyperIntica} and \texttt{HyperFLINT}, which are part of \texttt{SubTropica}~\cite{Giroux:2026tgd},
implement the algorithm of Brown and Panzer~\cite{Brown:2008um,Brown:2009ta,Panzer:2014gra,Panzer:2015ida,Panzer:2014caa}
in \textsc{Mathematica} and in \texttt{C++}, and \texttt{IntVolFLINT}, which we developed together with \texttt{IntVol},
extends \texttt{HyperFLINT} to integrals over the unit hypercube. The \texttt{C++} integrators work with exact arithmetic,
and \texttt{IntVolFLINT} is tried first for the many coefficients generated by the \texttt{Subtraction} method, while
\texttt{HyperIntica} converts the output of the \texttt{C++} integrators into MPLs.

\hspace{1cm} An integral that cannot be integrated by one routine is passed to the next one. When none of them succeeds,
the integral is reduced again from its MB form, for instance with the Barnes lemmas, with sums over towers of poles or with
another Euler representation, and the resulting cubes are integrated in the same way. A Laurent coefficient that receives a
contribution from a term that cannot be integrated is not evaluated and is omitted from the result. The failure of these
attempts, however, does not prove that the integral cannot be expressed in terms of MPLs. Before accepting a result, the
\texttt{C++} integrators check that the integral converges at the endpoints, and \texttt{IntVol} compares each result
with a numerical value of the integral, which never enters the analytic result. Independent terms are evaluated in parallel, and
their results are cached. The final MPLs can be evaluated numerically with \texttt{GiNaC}~\cite{Bauer:2000cp,Vollinga:2004sn}
to arbitrary precision.
\FloatBarrier

\subsection{The ExpandInt Method}
\label{subsec:hyperlog}

The method \texttt{ExpandInt} starts from the MB integrals produced by the
analytic continuation of Section~\ref{sec:nfoldMB} and expands them in
$\epsilon$ before converting them into Euler-type integrals, at the same stage as the method \texttt{SymbolicSum} of
Section~\ref{sec:symbolicsummation}. The expansion
acts on the Gamma functions whose arguments depend on $\epsilon$, through
\begin{align}
\Gamma(a+b\,\epsilon)
=
\Gamma(a)\,
\exp\bigg[\sum_{k=1}^{\infty}\frac{(b\,\epsilon)^k}{k!}\,\psi^{(k-1)}(a)\bigg],
\label{eq:gammaexpansion}
\end{align}
where $a$ may contain the integration variables. Each coefficient of the
expansion is therefore an MB integral in which $\epsilon$ appears only in a
prefactor and whose integrand contains products of polygamma functions. Since the
exponential in \eeqref{eq:gammaexpansion} produces products of an increasing number of
polygamma functions, the number of coefficient integrals grows rapidly
with the order of the expansion.

\hspace{1cm} Next, the Barnes lemmas~\cite{Smirnov:2012gma} are applied to the sum of the coefficient integrals that share a contour. The first lemma,
\begin{align}
\int\frac{\mathrm d z}{2\pi i}\,
\Gamma(a+z)\,\Gamma(b+z)\,\Gamma(c-z)\,\Gamma(d-z)
=
\frac{\Gamma(a+c)\,\Gamma(a+d)\,\Gamma(b+c)\,\Gamma(b+d)}{\Gamma(a+b+c+d)},
\label{eq:barnes1}
\end{align}
and the second lemma each perform one integration whenever the integrand has the
corresponding form in one of the variables, and corollaries of the lemmas cover
integrands with polygamma functions. When a contour has to be shifted before a lemma can be applied,
the residues of the poles that it crosses are added.
Finally, each remaining integral is converted into an
$\epsilon$-independent Euler-type integral, as described in
Section~\ref{subsec:conversion}, and integrated as described in
Section~\ref{subsec:hyperlogint}.

\subsection{The Subtraction Method}
\label{subsec:subtraction}

The method \texttt{Subtraction} converts each MB integral into an Euler-type integral with $\epsilon$
kept symbolic. The resulting integral contains $\epsilon$ in the
exponents of its parameters, and its poles in $\epsilon$ come from the boundary
of the hypercube. Such an integrand cannot be expanded in $\epsilon$ under
the integral sign, since the individual terms of the expansion diverge. Instead, the poles
have to be isolated before the expansion. For one variable and a simple pole, the
subtraction reads
\begin{equation}
\int_0^1 x^{-1+b\epsilon}\,R(x)\,\mathrm d x
=
\int_0^1 x^{-1+b\epsilon}\big[R(x)-R(0)\big]\,\mathrm d x
+\frac{R(0)}{b\epsilon},
\label{eq:subtraction}
\end{equation}
where the remainder on the right-hand side can be expanded in $\epsilon$ under the
integral sign and the subtraction term gives the pole explicitly. For several
variables, the singularities on all faces of the hypercube are subtracted simultaneously, with an
inclusion--exclusion over the edges and corners where these faces meet, and a
singularity that does not lie on a face of the hypercube is first mapped onto one by a
change of variables. Each order of the expanded remainder is then integrated
as described in Section~\ref{subsec:hyperlogint}.

\hspace{1cm} One-fold MB integrals are treated separately, since the sums over
their towers of poles are hypergeometric functions, whose argument is the
kinematic factor of the integrand up to a constant, and
\texttt{HypExp}~\cite{Huber:2005yg,Huber:2007dx} expands these functions in $\epsilon$. In both cases, the method thus
performs the expansion only after the subtraction of the singularities on the boundary or after
the summation of the towers of poles, and for this reason it often reaches higher orders in
$\epsilon$ than \texttt{ExpandInt}.

\FloatBarrier

\section{Symbolic Summation (\texorpdfstring{\tth{SymbolicSum}}{SymbolicSum})}
\label{sec:symbolicsummation}

In this section, we outline the method \texttt{SymbolicSum}, which evaluates the coefficient integrals by closing their contours and summing the resulting residue series analytically. The input of this method is the same as that of the method \texttt{ExpandInt}, namely the coefficient integrals of the $\epsilon$-expansion, to which the Barnes lemmas have been applied (option \cmd{BarnesReduce}). A typical coefficient integral has the form
\begin{align}
\int\frac{\mathrm d^N\mathbf z}{(2\pi i)^N}\,
\frac{\prod_i\Gamma\big(s_i(\mathbf z)\big)}{\prod_j\Gamma\big(t_j(\mathbf z)\big)}\,
\prod_p\psi^{(m_p)}\big(f_p(\mathbf z)\big)\,
\prod_l x_l^{z_l},
\label{eq:coefficientintegral}
\end{align}
where the $f_p$ are linear forms in $\mathbf z$, like the arguments $s_i$ and $t_j$ of the Gamma functions in \eeqref{eq:MBgeneral}. The evaluation can be divided into two parts, which are shown in the left column of Figure~\ref{fig:routes}. First, the series representations of the integral are derived with \texttt{MBConicHulls}. Second, these series are rewritten as nested sums and evaluated with \texttt{EvaluateMultiSums}~\cite{Schneider:2013zna}, as discussed in the following two subsections.

\subsection{Series Representations}
\label{subsec:series}
The series representations of an MB integral follow from the intersections of \textit{conic hulls}~\cite{Ananthanarayan:2020fhl,Banik:2022bmk} or, more efficiently for higher-fold integrals, from \textit{triangulations} of a set of points associated with the integral~\cite{Banik:2023rrz}, as implemented in \texttt{MBConicHulls}. Each representation $\sigma$ expresses the integral as a finite combination of multiple series,
\begin{align}
\sum_{j=1}^{r_\sigma}c_{\sigma j}\sum_{\mathbf n\ge 0}
\frac{A_{\sigma j}(\mathbf n)}{B_{\sigma j}(\mathbf n)}\,
\prod_l x_l^{\,p_{\sigma jl}(\mathbf n)+\alpha_{\sigma jl}},
\label{eq:seriesrep}
\end{align}
where, schematically, $A_{\sigma j}$ and $B_{\sigma j}$ collect the Gamma and polygamma functions evaluated at the residues, the $p_{\sigma jl}$ are linear forms in the summation indices $\mathbf n$, and the coefficients $c_{\sigma j}$ and exponents $\alpha_{\sigma jl}$ do not depend on $\mathbf n$. Since polygamma functions have the same poles as Gamma functions, their arguments can be treated in the same way as those of the Gamma functions~\cite{Banik:2025kwa}, and the polygamma functions are rewritten as derivatives of Gamma functions with respect to auxiliary variables, which are removed after the residues have been taken. The representations converge in different regions of the kinematic variables and differ in the number of series they contain. The representation with the fewest series that converges at the kinematic point is summed first.

\subsection{Evaluation of Nested Sums}
\label{subsec:nestedsums}

In the summand of \eeqref{eq:seriesrep}, Pochhammer symbols and ratios of Gamma functions whose arguments differ by integers become rational functions of the summation indices, while polygamma functions become harmonic sums~\cite{Vermaseren:1998uu,Blumlein:1998if}, denoted by $S_{\vec m}(n)$. Each series thus takes the form
\begin{align}
\sum_{\mathbf n\ge 0} h(\mathbf n)\prod_q S_{\vec m_q}\bigl(\lambda_q(\mathbf n)\bigr),
\label{eq:nestedsum}
\end{align}
where $h$ is a hypergeometric term in $\mathbf n$ and the $\lambda_q$ are linear forms in $\mathbf n$. Using the creative telescoping and recurrence solving of \texttt{Sigma}~\cite{zbMATH05660491,Schneider:2021lfu,Schneider:2014wnh,Schneider:2013uan} and the algebraic relations of \texttt{HarmonicSums}~\cite{Ablinger:2009ovq,Ablinger:2012ufz,Ablinger:2018cja,Ablinger:2016lzr,Ablinger:2014rba,Ablinger:2013eba,Ablinger:2015gdg,Ablinger:2018pwq,Ablinger:2019mkx,Ablinger:2013cf,Ablinger:2014bra,Ablinger:2011te,Blumlein:1998if,Blumlein:2003gb,Blumlein:2009ta,Remiddi:1999ew,Vermaseren:1998uu}, \texttt{EvaluateMultiSums}~\cite{Schneider:2013zna,Schneider:2013uan} evaluates these nested sums from inside to outside. For integrals without kinematic variables, the sums give constants, such as multiple zeta values and, more generally, MPLs at unit argument. With kinematic variables, the results are infinite S-sums~\cite{Moch:2001zr,Ablinger:2013cf}, which are converted with generating functions into generalised harmonic polylogarithms~\cite{Ablinger:2013cf}, that is, MPLs whose letters depend on the kinematic variables. These functions contain the harmonic polylogarithms~\cite{Remiddi:1999ew} with the letters $0$ and $\pm1$ as a special case, and \texttt{MBAnalytica} rewrites them in the notation of \eeqref{eq:MPL}. As a result, the three methods give their results in the same class of functions.

\hspace{1cm} One-fold integrals of hypergeometric type are treated separately and summed directly. Their residue series are expanded in $\epsilon$ in terms of harmonic sums of the summation index, which are then summed with generating functions into MPLs with the letters $0$ and $1$. The result is accepted only if its Taylor coefficients agree exactly with those of the series, and otherwise the sums are evaluated with \texttt{EvaluateMultiSums} as described above.

\subsection{Comparison with the Integration Methods}
\label{subsec:comparison}

The method \texttt{SymbolicSum} fails when no series representation converges at the kinematic point, when the summand is too large to be summed, or when the recurrences have no d'Alembertian solution. Moreover, since the nested sums grow quickly with the order of the expansion, the highest orders of multifold integrals are reached more quickly by the integration methods. Since summability does not imply linear reducibility, nor vice versa, the summation and integration methods are \textit{complementary}, and their agreement, wherever both succeed, provides an independent check of the result. At the orders that it reaches, the summation method is often the fastest one, both for integrals with and without kinematic variables, whereas the \texttt{Subtraction} method typically reaches the highest orders, as shown by the comparisons in Section~\ref{sec:Applications}.

\section{Manual}
\label{sec:manual}

The aim of this section is to provide the minimal information needed to set up \texttt{MBAnalytica}, load its dependencies and run its main top-level command, which we illustrate with a worked example.

\subsection{Installation}
\label{subsec:installation}

\texttt{MBAnalytica} is publicly available at
\begin{center}
\href{https://github.com/MBAnalytica/MBAnalytica}{\texttt{github.com/MBAnalytica/MBAnalytica}}
\end{center}
and is distributed under the GNU General Public License v3. It is written in \textsc{Mathematica}, requires version~14 or later and has been tested with version~15.0 on Linux and macOS.

\hspace{1cm} \texttt{MBAnalytica} relies on several external packages and libraries, each corresponding to one of the steps of the methods described in Sections~\ref{sec:symbolicintegration} and~\ref{sec:symbolicsummation}. The integrator \texttt{HyperIntica} of \texttt{SubTropica}~\cite{Giroux:2026tgd} and \texttt{IntVolFLINT}, an extension of the \texttt{SubTropica} integrator \texttt{HyperFLINT}, are shipped with \texttt{MBAnalytica} in modified versions that differ from the public release. On the other hand, \texttt{MB}~\cite{Czakon:2005rk}, \texttt{MBresolve}~\cite{Smirnov:2009up} and \texttt{barnesroutines} of \texttt{MBtools}, \texttt{MBConicHulls}~\cite{Banik:2022bmk}, \texttt{PolyLogTools}~\cite{Duhr:2019tlz}, \texttt{HPL}~\cite{Maitre:2005uu,Maitre:2007kp} and \texttt{HypExp}~\cite{Huber:2005yg,Huber:2007dx} are downloaded automatically during the installation from the web pages of their authors, and their checksums are verified.

\hspace{1cm} The remaining dependencies, which fall into two groups, must be installed by the user. First, the packages \texttt{HarmonicSums}, \texttt{Sigma} and \texttt{EvaluateMultiSums} of the Research Institute for Symbolic Computation (RISC), which are distributed as encoded \textsc{Mathematica} packages and are required by the \texttt{SymbolicSum} method, must be obtained from the web pages of RISC, given in the program summary, and placed in one folder. They are not part of \texttt{MBAnalytica} and are not covered by its license. RISC provides them under the license conditions given on its web pages, which also list the papers to be cited when these packages are used. Whenever the method \texttt{SymbolicSum} is used, the papers on \texttt{HarmonicSums}~\cite{Ablinger:2009ovq,Ablinger:2012ufz,Ablinger:2018cja,Ablinger:2016lzr,Ablinger:2014rba,Ablinger:2013eba,Ablinger:2015gdg,Ablinger:2018pwq,Ablinger:2019mkx,Ablinger:2013cf,Ablinger:2014bra,Ablinger:2011te,Blumlein:1998if,Blumlein:2003gb,Blumlein:2009ta,Remiddi:1999ew,Vermaseren:1998uu}, \texttt{Sigma}~\cite{zbMATH05660491,Schneider:2021lfu} and \texttt{EvaluateMultiSums}~\cite{Schneider:2013uan,Schneider:2013zna} listed there should therefore be cited as well. Second, the \texttt{ExpandInt} and \texttt{Subtraction} methods require a few system libraries and tools (a \texttt{C++} compiler, \texttt{cmake}, \texttt{GMP}, \texttt{MPFR}, \texttt{FLINT} and the \texttt{GiNaC} shell \texttt{ginsh}), and parts of their evaluation of integrals with kinematic variables require \texttt{Python}~3 with \texttt{numpy}, \texttt{scipy} and \texttt{sympy}. Once these dependencies are installed, the user can clone the \texttt{MBAnalytica} repository and install the package with
\begin{lstlisting}[language=bash]
git clone https://github.com/MBAnalytica/MBAnalytica.git
cd MBAnalytica
make deps                       # installs the missing system packages
make install RISC=/path/to/RISC # downloads MB, MBConicHulls, PolyLogTools,
                                # HPL, HypExp and the HPL tables, builds
                                # HyperFLINT, writes config.m and adds the
                                # folder to Mathematica's $Path
make test                       # optional: checks the installation with
                                # the available methods
\end{lstlisting}
where \texttt{/path/to/RISC} should be replaced by the absolute path to the folder that contains the packages \texttt{HarmonicSums}, \texttt{Sigma} and \texttt{EvaluateMultiSums}, unless these are already on \texttt{\$Path}. \texttt{MBAnalytica} supplements the tables of \texttt{HPL}, which reach weight six, with tables of weights seven to ten, generated with the multiple zeta value data mine~\cite{Blumlein:2009cf} for all four weights. The tables of weights nine and ten are downloaded during the installation, unless a local copy is supplied with \texttt{make TABLES=/path}.
If a dependency is missing, only the methods and features that rely on it are disabled.

\subsection{Loading and Checking the Installation}
\label{subsec:loading}

After \texttt{make install}, the package is loaded from \textsc{Mathematica} with
\begin{lstlisting}[language=Mathematica]
<< MBAnalytica.wl
\end{lstlisting}
which prints the version, the authors and the methods available on the machine, for instance \texttt{Methods available: SymbolicSum, ExpandInt, Subtraction}. In addition, the command \cmd{MBAnalyticaCheck[]} (see Appendix~\ref{app:MBAnalyticaCheck}) lists all dependencies and explains how to obtain the missing ones and which methods they affect, and the global variable \cmd{\$MBAnalyticaMethods} contains the list of the available methods. The repository also contains the notebook \texttt{Examples.nb}, which provides examples of the top-level commands described below and in Appendix~\ref{app:functions}.

\subsection{The Top-Level Command \cmd{MBEvaluate[]}}
\label{subsec:mbevaluate}

The main top-level command of \texttt{MBAnalytica} is \cmd{MBEvaluate[]}. It takes as input an MB integrand and a target order in the regulator, and returns, in terms of MPLs, the coefficients of the Laurent expansion of the integral that it can evaluate.

\begin{lstlisting}[language=Mathematica]
MBEvaluate[MBInt, {Eps, Ord}]
MBEvaluate[MBInt, Vars, {Eps, Ord}]
\end{lstlisting}

\paragraph{Description:} Computes the Laurent expansion in \texttt{Eps} up to order \texttt{Ord} of the MB integral \texttt{MBInt}, starting from its leading pole, in terms of MPLs.

\paragraph{Arguments:} \texttt{MBInt} is the MB integrand of \eeqref{eq:MBgeneral}, a product of Gamma and polygamma functions of linear arguments and powers of kinematic variables. The integration variables are detected automatically as the symbols other than \texttt{Eps} in the arguments of the Gamma and polygamma functions, so that these arguments must not contain further symbolic parameters. The contours do not have to be specified, since, as usual, they are straight lines on which the arguments of all Gamma functions have positive real parts for some value of \texttt{Eps}, which \texttt{MBresolve} determines. For the integrals for which \texttt{MBresolve} finds no such contours, the integration methods use their own analytic continuation (see Internals). \texttt{Vars} is an optional list of the kinematic variables, which are otherwise detected automatically as the remaining symbols of \texttt{MBInt}. \texttt{Eps} is the symbol of the dimensional regulator, and \texttt{Ord} is the highest order of the Laurent expansion to be computed.

\paragraph{Return value:} The sum of the evaluated Laurent coefficients from the leading pole to $\mathtt{Eps}^{\mathtt{Ord}}$, each multiplied by its power of \texttt{Eps} and expressed in terms of the MPLs of \eeqref{eq:MPL}, logarithms and zeta values. By default, the real part of every coefficient is returned, while the option \cmd{Complex -> True} retains the full complex value. Each power of a base of the integral takes its principal value, and the coefficients are valid whenever all bases are positive, or on the domain given with \cmd{ParameterAssumptions}. Where the branch cuts of the MPLs in the result could differ from those of the bases, the result is returned as a \texttt{ConditionalExpression}, and a result of the \texttt{SymbolicSum} method can also carry the region in which the summed series converge. A coefficient that none of the methods can evaluate is omitted from the sum, and the package issues a warning that gives its order and the reason. Such a coefficient is undetermined and must not be interpreted as zero. If no coefficient is evaluated, the result is \texttt{\$Failed}.

\paragraph{Options:}
\cmd{MBEvaluate[]} accepts the following options:
\begin{itemize}
    \item \cmd{Method} selects the evaluation method. The accepted values are \texttt{"SymbolicSum"}, \texttt{"ExpandInt"} and \texttt{"Subtraction"}, each of which uses only the corresponding method, and \texttt{Automatic}, which is the default value. With \texttt{Automatic}, the methods available on the machine are tried in this order, each of them only for the orders that the preceding ones did not evaluate.

    \item \cmd{Complex} controls which part of the result is returned. The default value \texttt{False} returns the exact real part for real kinematic variables, in which the real and imaginary parts of the functions that are not proved to be real are kept explicitly, as \texttt{Re[G[...]]} and \texttt{Im[G[...]]}. The value \texttt{True} returns the full complex value.

    \item \cmd{ParameterAssumptions} restricts the kinematic variables to a domain, given, as for \cmd{Assumptions}, by a list of conditions such as \texttt{\{0 < x < 1, 0 < y < 1\}}, on which the real part is then taken. With the default value \texttt{True}, the result is valid wherever all bases are positive.

    \item \cmd{BarnesReduce} controls whether the first and second Barnes lemmas are applied before the \texttt{SymbolicSum} method evaluates the integral. The default value is \texttt{True}.

    \item \cmd{Verbose} controls the amount of progress information printed during the computation. The default value is \texttt{False}. When it is set to \texttt{True}, one line is printed for each stage of the calculation.
\end{itemize}
In addition, the number of parallel subkernels and the folder of the caches are set by the global variables \cmd{\$KernelLaunch} and \cmd{\$MBAnalyticaCacheDirectory}, which are described in Appendix~\ref{app:globals}.

\paragraph{Internals:} \cmd{MBEvaluate[]} is a top-level wrapper. It determines the leading pole from the MB integrals returned by \texttt{MBresolve} or, when \texttt{MBresolve} finds no straight contours, from the analytic continuation implemented in the integration methods. It then passes these integrals to the methods of Sections~\ref{sec:symbolicintegration} and~\ref{sec:symbolicsummation}, which evaluate independent terms in parallel and cache their results, so that later evaluations can reuse them.

\subsection{Example of a One-Fold Integral}
\label{sec:example}

We illustrate the use of \texttt{MBAnalytica} on the one-fold integral of the installation test,
\begin{align}
J(\epsilon)
={}&
\frac{e^{2(\gamma_E+i\pi)\epsilon}\,\Gamma(\epsilon)\,\Gamma(1-2\epsilon)\,\Gamma(2-4\epsilon)\,\Gamma(4-4\epsilon)}
     {\Gamma(2-2\epsilon)\,\Gamma(4-8\epsilon)}
\nonumber\\
&\times
\int\frac{\mathrm dz}{2\pi i}\,
\frac{\Gamma(-z)\,\Gamma(1-z-3\epsilon)\,\Gamma(1+z-\epsilon)\,\Gamma(z+\epsilon)^2}
     {\Gamma(2+z-3\epsilon)}\,.
\label{eq:exampleI}
\end{align}
As $\epsilon\to0$, the poles of $\Gamma(z+\epsilon)$ and $\Gamma(-z)$ at $z=-\epsilon$ and $z=0$ pinch the contour. Therefore, the integral has to be continued analytically, and together with the prefactor $\Gamma(\epsilon)$, the continuation produces a pole of third order in $\epsilon$. In \textsc{Mathematica}, the integrand is entered as it stands, and the expansion through $\epsilon^0$ is obtained as follows,
\begin{lstlisting}[language=Mathematica,literate={->}{{$\to$}}1 {\\[Epsilon]}{{$\epsilon$}}1]
In[]:=  MB1 = E^(2 (EulerGamma + I Pi) \[Epsilon]) Gamma[\[Epsilon]] Gamma[1 - 2 \[Epsilon]]
          Gamma[2 - 4 \[Epsilon]] Gamma[4 - 4 \[Epsilon]]/(Gamma[2 - 2 \[Epsilon]] Gamma[4 - 8 \[Epsilon]])
          Gamma[-z] Gamma[1 - z - 3 \[Epsilon]] Gamma[1 + z - \[Epsilon]] Gamma[z + \[Epsilon]]^2/
          Gamma[2 + z - 3 \[Epsilon]];

In[]:=  MBEvaluate[MB1, {\[Epsilon], 0}]
Out[]=  13600/27 - (647 Pi^2)/18 + 1/\[Epsilon]^3 + 25/(3 \[Epsilon]^2)
        + (584/9 - (13 Pi^2)/3)/\[Epsilon] - (380 Zeta[3])/3
\end{lstlisting}
that is,
\begin{equation}
\mathrm{Re}\,J(\epsilon)
=
\frac{1}{\epsilon^3}
+\frac{25}{3\,\epsilon^2}
+\frac{1}{\epsilon}\Big(\frac{584}{9}-\frac{13\pi^2}{3}\Big)
+\frac{13600}{27}-\frac{647\pi^2}{18}-\frac{380}{3}\,\zeta_3
+\mathcal O(\epsilon)\,,
\label{eq:exampleIval}
\end{equation}
for real $\epsilon$, which is the part returned by default. With the option \cmd{Method -> "SymbolicSum"}, \cmd{"ExpandInt"} or \cmd{"Subtraction"}, the same call evaluates the integral with a single method, and the three methods return identical results, in agreement with the numerical check of Section~\ref{subsec:app-numerics}. Table~\ref{tab:timings} lists the orders reached by each method and the corresponding wall-clock times, measured with \textsc{Mathematica}~15.0 on a Linux workstation. In particular, the \texttt{Subtraction} method reaches $\epsilon^5$, where the coefficient is of weight up to eight and contains the multiple zeta value $\zeta_{5,3}$. This example and further worked examples for each application of Section~\ref{sec:Applications} are collected in the notebook \texttt{Examples.nb} in the \texttt{MBAnalytica} repository.

\begin{table}[!htb]
\centering
\small
\begin{tabular}{@{}l c r@{}}
\toprule
Method & Orders & Time\\
\midrule
\texttt{SymbolicSum}       & $\epsilon^{-3}\ldots\epsilon^{0}$ & 17\,s\\
\texttt{ExpandInt}    & $\epsilon^{-3}\ldots\epsilon^{1}$ & 149\,s\\
\texttt{Subtraction} & $\epsilon^{-3}\ldots\epsilon^{5}$ & 222\,s\\
\bottomrule
\end{tabular}
\caption{The orders of the integral of \eeqref{eq:exampleI} evaluated with each method and the wall-clock times of \cmd{MBEvaluate[]}.}
\label{tab:timings}
\end{table}

\FloatBarrier
\section{Applications}\label{sec:Applications}

Since \texttt{MBAnalytica} takes as input the integrand of an MB representation, it is applicable to a broad class of problems in which such representations arise. In this section, we illustrate this with four classes of examples: hypergeometric functions of up to three variables, whose expansions are available from dedicated packages; angular phase-space integrals that depend on several kinematic variables; a seven-fold master integral for Higgs boson production at N$^4$LO; and cosmological correlators. In each case, we compare the results with independent evaluations.

\subsection{Hypergeometric Functions}
\label{subsec:app-hyp}

Hypergeometric functions are the simplest MB integrals. In loop and phase-space calculations in dimensional regularisation, their parameters depend on the regulator, and one is interested in their expansions around integer or half-integer values of the parameters. For one variable, \texttt{HypExp}~\cite{Huber:2005yg,Huber:2007dx} expands the Gauss function ${}_2F_1$ and the functions ${}_pF_{p-1}$ around integer and half-integer parameters in terms of harmonic polylogarithms. For several variables, \texttt{MultiHypExp}~\cite{Bera:2022ecn,Bera:2023pyz} expands, among others, the Appell functions in terms of MPLs by solving their differential equations order by order. Both packages therefore provide independent checks of \texttt{MBAnalytica}, which evaluates the same functions from their MB representations. The hypergeometric structures of Feynman integrals, with functions of up to four variables such as those of Exton type, were also studied in~\cite{Blumlein:2021hbq}, together with algorithms for their series expansions.

\hspace{1cm} We first consider the Gauss function, which, for $0<x<1$, has the MB representation~\cite{Smirnov:2012gma}
\begin{align}
{}_2F_1(a,b;c;x)
={}&
\frac{\Gamma(c)}{\Gamma(a)\,\Gamma(b)\,\Gamma(c-a)\,\Gamma(c-b)}
\nonumber\\
&\times\int\frac{\mathrm dz}{2\pi i}\,\Gamma(a+z)\,\Gamma(b+z)\,\Gamma(c-a-b-z)\,\Gamma(-z)\,(1-x)^z\,,
\label{eq:2F1MB}
\end{align}
a balanced one-fold integral in the kinematic variable $y=1-x$. For instance, for $a=1$, $b=\epsilon$ and $c=1-\epsilon$, the poles of $\Gamma(\epsilon+z)$, $\Gamma(-2\epsilon-z)$ and $\Gamma(-z)$ pinch the contour as $\epsilon\to0$, and the analytic continuation compensates the double zero of the prefactor. The integrand is entered as it stands, and the expansion through $\epsilon^5$ is obtained as follows,
\begin{lstlisting}[language=Mathematica,literate={->}{{$\to$}}1 {\\[Epsilon]}{{$\epsilon$}}1]
In[]:=  F21 = Gamma[1 - \[Epsilon]]/(Gamma[\[Epsilon]] Gamma[-\[Epsilon]] Gamma[1 - 2 \[Epsilon]])
          Gamma[1 + z] Gamma[\[Epsilon] + z] Gamma[-2 \[Epsilon] - z] Gamma[-z] y^z;

In[]:=  MBEvaluate[F21, {\[Epsilon], 5}, ParameterAssumptions -> {0 < y < 1}]
\end{lstlisting}
where the option \cmd{ParameterAssumptions} restricts $y$ to the unit interval, on which the real part is taken. Its first orders read
\begin{equation}
{}_2F_1(1,\epsilon;1-\epsilon;x)=1-\epsilon\ln y+\epsilon^2\Big[\frac{\pi^2}{6}+G(0,1;y)-\ln(1-y)\ln y+\ln^2y\Big]+\mathcal O(\epsilon^3)\,,
\label{eq:2F1val}
\end{equation}
that is, $1-\epsilon\ln(1-x)+\epsilon^2[\mathrm{Li}_2(x)+\ln^2(1-x)]+\mathcal O(\epsilon^3)$, the form given by \texttt{HypExp}. All three methods evaluate all coefficients through $\epsilon^5$, of weight up to five, in agreement with \texttt{HypExp}, which, being dedicated to these functions, is much faster.

\hspace{1cm} More generally, the generalised hypergeometric functions and the Appell functions have MB representations with one fold per variable. For ${}_pF_{p-1}$ and $F_1$, they read
\begin{align}
{}_pF_{p-1}(\mathbf a;\mathbf b;x)
={}&
\frac{\prod_{j}\Gamma(b_j)}{\prod_{i}\Gamma(a_i)}\int\frac{\mathrm dz}{2\pi i}\,\Gamma(-z)\,\frac{\prod_{i=1}^{p}\Gamma(a_i+z)}{\prod_{j=1}^{p-1}\Gamma(b_j+z)}\,(-x)^z\,,
\label{eq:pFqMB}\\
F_1(a;b_1,b_2;c;x,y)
={}&
\frac{\Gamma(c)}{\Gamma(a)\,\Gamma(b_1)\,\Gamma(b_2)}\int\frac{\mathrm dz_1}{2\pi i}\frac{\mathrm dz_2}{2\pi i}\,\Gamma(-z_1)\,\Gamma(-z_2)
\nonumber\\
&\times\frac{\Gamma(a+z_1+z_2)\,\Gamma(b_1+z_1)\,\Gamma(b_2+z_2)}{\Gamma(c+z_1+z_2)}\,(-x)^{z_1}(-y)^{z_2}\,,
\label{eq:F1MB}
\end{align}
and $F_2$, $F_3$ and $F_4$ have analogous two-fold representations, with other ratios of Gamma functions. All of these integrals are balanced. In the same way, the functions of three variables
\begin{align}
T_1(x_1,x_2,x_3)
={}&
\sum_{n_1,n_2,n_3\ge0}\frac{(\epsilon)_{n_1+n_2+n_3}}{n_1!\,n_2!\,n_3!}\prod_{i=1}^3\frac{(\epsilon)_{n_i}}{(1+\epsilon)_{n_i}}\,x_i^{n_i}\,,
\nonumber\\
T_3(x_1,x_2,x_3)
={}&
\sum_{n_1,n_2,n_3\ge0}\frac{1}{(1+\epsilon)_{n_1+n_2+n_3}}\prod_{i=1}^3\frac{(\epsilon)_{n_i}^2}{n_i!}\,x_i^{n_i}\,,
\label{eq:T13}
\end{align}
and $T_2$, which is $T_1$ with $(1+\epsilon)_{n_i}$ replaced by $(-\epsilon)_{n_i}$, become three-fold MB integrals, for instance
\begin{equation}
T_3(x_1,x_2,x_3)=\frac{\Gamma(1+\epsilon)}{\Gamma(\epsilon)^6}\int\frac{\mathrm d^3\mathbf z}{(2\pi i)^3}\,\frac{\prod_{i=1}^3\Gamma(-z_i)\,\Gamma(\epsilon+z_i)^2\,(-x_i)^{z_i}}{\Gamma(1+\epsilon+z_1+z_2+z_3)}\,.
\label{eq:T3MB}
\end{equation}
With these representations, we have evaluated the examples distributed with \texttt{MultiHypExp}, with the same parameters and through the same orders, namely twenty-six of its twenty-nine functions of one variable (the other three are polynomials), its sixteen Appell functions and its three functions of three variables, $T_1$, $T_2$ and $T_3$. We do not include its Horn functions, whose series contain Pochhammer symbols such as $(a)_{m-n}$, since MB integrals of this form do not reproduce these series. An Appell function is entered in the same way as the Gauss function, with one MB variable per kinematic variable. All coefficients agree with the outputs stored in the example notebooks of \texttt{MultiHypExp} and with the series themselves, expanded in $\epsilon$ term by term and summed numerically.

\hspace{1cm} Table~\ref{tab:hyp} compares the wall-clock times for representative examples with those of \texttt{MultiHypExp}, measured on the same machine for one and two variables. For one variable, \texttt{SymbolicSum}, which sums the one-fold series directly as described in Section~\ref{subsec:nestedsums}, evaluates all twenty-six functions in less than a minute each, including ${}_9F_8(1^9;\epsilon^8;x)$, whose expansion starts at $\epsilon^{-8}$. \texttt{Subtraction} evaluates twenty-two of them and \texttt{ExpandInt} sixteen, together with the lower orders of the others. Six of these functions, with the highest-order poles, are not included in the comparison, since \texttt{MultiHypExp} did not complete them in our runs.

\hspace{1cm} For two variables, \texttt{Subtraction} evaluates all ten Appell functions $F_1$, $F_2$ and $F_3$ within about two minutes each, \texttt{ExpandInt} five of them, together with the lower orders of the others, and \texttt{SymbolicSum} three. \texttt{MultiHypExp} is faster for most of these functions, while \texttt{Subtraction} is faster for $F_3$. The coefficients of $F_4$, on the other hand, contain the square root of the K\"all\'en function $\lambda(1,x,y)=(1-x-y)^2-4xy$, as the results of \texttt{MultiHypExp} show. For these integrals, the integration methods find no linearly reducible parametric representation, and the summation does not finish, so that the expansions of $F_4$ cannot yet be obtained with \texttt{MBAnalytica}.

\hspace{1cm} For three variables, the example notebooks of \texttt{MultiHypExp} record hours of CPU time, which we did not remeasure. \texttt{Subtraction} and \texttt{ExpandInt} evaluate all three functions within a few minutes, and \texttt{SymbolicSum} evaluates $T_1$ and $T_3$ in less than half a minute. For instance, we obtain
\begin{equation}
T_1(x_1,x_2,x_3)=1+\epsilon^2\big[\mathrm{Li}_2(x_1)+\mathrm{Li}_2(x_2)+\mathrm{Li}_2(x_3)\big]+\mathcal O(\epsilon^3)\,.
\label{eq:T1val}
\end{equation}

\begin{table}[!htb]
\centering
\small
\setlength{\tabcolsep}{4pt}
\begin{tabular}{@{}l c r rrr@{}}
\toprule
Function & Orders & \texttt{MultiHypExp} & \texttt{SymbolicSum} & \texttt{ExpandInt} & \texttt{Subtraction}\\
\midrule
${}_2F_1(1,3\epsilon;1-\epsilon)$ & $\epsilon^{0}\ldots\epsilon^{5}$ & 2.4\,s & 13\,s & 177\,s & 55\,s\\
${}_3F_2(1,1,1;\epsilon,2\epsilon)$ & $\epsilon^{-2}\ldots\epsilon^{3}$ & 10.7\,s & 14\,s & 226\,s & 61\,s\\
${}_4F_3(\epsilon^4;(1+\epsilon)^3)$ & $\epsilon^{0}\ldots\epsilon^{5}$ & 5.0\,s & 12\,s & 54\,s & 50\,s\\
\midrule
$F_1(\epsilon,\epsilon,\epsilon;1+\epsilon)$ & $\epsilon^{0}\ldots\epsilon^{3}$ & 6.2\,s & 46\,s & 60\,s & 55\,s\\
$F_2(1;1,1;\epsilon,\epsilon)$ & $\epsilon^{-2}\ldots\epsilon^{1}$ & 76\,s & $>$30\,min & 94\,s & 67\,s\\
$F_3(1,1;1,1;\epsilon)$ & $\epsilon^{-1}\ldots\epsilon^{2}$ & 191\,s & $>$30\,min & 416\,s$^\ddagger$ & 64\,s\\
\midrule
$T_1(x_1,x_2,x_3)$ & $\epsilon^{0}\ldots\epsilon^{2}$ & 2.5\,h$^\dagger$ & 20\,s & 56\,s & 55\,s\\
$T_2(x_1,x_2,x_3)$ & $\epsilon^{0}\ldots\epsilon^{2}$ & 3.2\,h$^\dagger$ & --- & 145\,s & 127\,s\\
$T_3(x_1,x_2,x_3)$ & $\epsilon^{0}\ldots\epsilon^{3}$ & 13.6\,h$^\dagger$ & 24\,s & 64\,s & 60\,s\\
\bottomrule
\end{tabular}

\caption{Orders and wall-clock times of \cmd{MBEvaluate[]} with each method and of \texttt{MultiHypExp} for representative examples, where $a^k$ denotes $k$ equal parameters $a$. The times marked with $^\dagger$ are the CPU times recorded in the example notebooks of \texttt{MultiHypExp}, and $^\ddagger$ marks an evaluation through $\epsilon^1$ only.}
\label{tab:hyp}
\end{table}

\subsection{Angular Phase-Space Integrals}
\label{subsec:app-angular}

Our second application involves integrals with several kinematic variables. Phase-space integrals in real-emission calculations can be decomposed, in a suitably chosen frame, into radial and angular parts~\cite{Schellekens:1981kq, vanNeerven:1985xr, Beenakker:1988bq, Somogyi:2011ir, Lyubovitskij:2021ges,Ahmed:2024owh}, where the radial part depends on the process, while the angular part is universal. With $n$ denominators and the powers $j_k$, its MB representation reads~\cite{Ahmed:2024pxr,Ahmed:2025yrx}
\begin{align}
\Omega_{j_1\ldots j_n}(\{v_{kl}\},\epsilon)
={}&
\frac{2^{2-j-2\epsilon}\,\pi^{1-\epsilon}}{\prod_{k=1}^n\Gamma(j_k)\,\Gamma(2-j-2\epsilon)}
\int\prod_{k\le l}\frac{\mathrm dz_{kl}}{2\pi i}\,\Gamma(-z_{kl})\,v_{kl}^{\,z_{kl}}
\nonumber\\*
&\times
\prod_{k=1}^n\Gamma(j_k+z_k)\;\Gamma(1-j-\epsilon-z)\,,
\label{eq:angularMB}
\end{align}
where $j=\sum_k j_k$, $z=\sum_{k\le l}z_{kl}$, and $z_k$ is the sum of all $z_{lm}$ with $k$ among their indices, $z_{kk}$ counted twice. Here, $v_{kl}=p_k\cdot p_l/2$ for $k\neq l$ and $v_{kk}=p_k^2/4$, and the variable $z_{kk}$ is absent when $p_k$ is massless. Since $\Omega$ is homogeneous in each $p_k$, the momenta can be normalised to unit energy, so that each nonvanishing $v_{kl}$ lies in the unit interval. As in~\cite{Ahmed:2024pxr}, we take $j_k=1$ and the normalisation $I=2^{-1+2\epsilon}\pi^{\epsilon}\,\Gamma(1-2\epsilon)/\Gamma(1-\epsilon)\,\Omega$. The integral with $n$ denominators is an MB integral with one fold per nonvanishing variable $v_{kl}$, and the integrand of \eeqref{eq:angularMB} is passed to \cmd{MBEvaluate[]} as it stands, with the $v_{kl}$ as its kinematic variables.

\hspace{1cm} For two massless denominators, the integral is one-fold, and all three methods give
\begin{equation}
I_{11}(v_{12},\epsilon)
=
\frac{\pi}{v_{12}}\Big[-\frac{1}{\epsilon}+\ln v_{12}
+\epsilon\Big(G(0,1;1-v_{12})-\frac12\ln^2v_{12}\Big)\Big]
+\mathcal O(\epsilon^2)\,,
\label{eq:angI11}
\end{equation}
in agreement with the expansion of its closed form in terms of a Gauss hypergeometric function. For three massless denominators, the integral is three-fold with three kinematic variables, and all three methods give
\begin{align}
I_{111}(v_{12},v_{13},v_{23},\epsilon)
={}&
-\frac{\pi\,\sigma}{4\epsilon}
+\frac{\pi}{4}\,\sigma\ln(v_{12}v_{13}v_{23})
\nonumber\\
&-\frac{\pi}{2}\Big(\frac{\ln v_{12}}{v_{13}v_{23}}+\frac{\ln v_{13}}{v_{12}v_{23}}+\frac{\ln v_{23}}{v_{12}v_{13}}\Big)
+\mathcal O(\epsilon)\,,
\label{eq:angI111}
\end{align}
with $\sigma=1/(v_{12}v_{13})+1/(v_{12}v_{23})+1/(v_{13}v_{23})$.

\hspace{1cm} With one massive momentum, the integral becomes four-fold, with the additional variable $v_{11}$, and all three methods evaluate its coefficient of $\epsilon^0$. Similarly, for four denominators, massless or with one massive momentum, the integrals are six- and seven-fold, and all three methods evaluate the coefficient of $\epsilon^{-1}$. All coefficients agree numerically with the published results~\cite{Ahmed:2024pxr,Ahmed:2025yrx} at $(v_{12},v_{13},v_{23})=(\frac13,\frac15,\frac27)$, $v_{11}=\frac1{10}$ and $(v_{14},v_{24},v_{34})=(\frac29,\frac3{11},\frac14)$.

\begin{table}[!htb]
\centering
\small
\setlength{\tabcolsep}{4pt}
\begin{tabular}{@{}l c c c rrr@{}}
\toprule
Integral & Folds & Orders & Refs. & \texttt{SymbolicSum} & \texttt{ExpandInt} & \texttt{Subtraction}\\
\midrule
$I_{11}$, two massless & 1 & $\epsilon^{-1}\ldots\epsilon^{1}$ & \cite{Somogyi:2011ir,Lyubovitskij:2021ges} & 15\,s & 61\,s & 61\,s\\
$I_{111}$, three massless & 3 & $\epsilon^{-1}\ldots\epsilon^{0}$ & \cite{Ahmed:2024pxr,Haug:2024yfi} & 12\,s & 60\,s & 71\,s\\
$I_{111}$, one massive & 4 & $\epsilon^{-1}\ldots\epsilon^{0}$ & \cite{Ahmed:2024pxr,Haug:2024yfi} & 17\,s & 62\,s & 72\,s\\
$I_{1111}$, four massless & 6 & $\epsilon^{-1}$ & \cite{Ahmed:2025yrx,Haug:2025sre,Smirnov:2024pbj} & 23\,s & 62\,s & 78\,s\\
$I_{1111}$, one massive & 7 & $\epsilon^{-1}$ & \cite{Ahmed:2025yrx,Haug:2025sre,Salvatori:2024nva} & 31\,s & 63\,s & 74\,s\\
\bottomrule
\end{tabular}
\caption{Orders evaluated, reproduced results and wall-clock times of \cmd{MBEvaluate[]} with each method for the angular integrals with all $j_k=1$.}
\label{tab:angular}
\end{table}

\hspace{1cm} The published results extend to higher orders, to $\epsilon^2$ for three massless denominators and to $\epsilon^1$ with one massive momentum~\cite{Ahmed:2024pxr}, and to $\epsilon^0$ for four denominators~\cite{Ahmed:2025yrx}, where the letters of the MPLs contain square roots of polynomials in the kinematic variables. In the current version of \texttt{MBAnalytica}, the coefficients of $\epsilon^1$ for three denominators and of $\epsilon^0$ for four denominators are not evaluated. Some of their coefficient integrals, for three massless denominators, are two-fold integrals with the Gamma functions of the Appell function $F_4$, which cannot be integrated by the integration methods, and the summation method does not finish for them. However, all coefficients that are evaluated are exact. Table~\ref{tab:angular} summarises the orders evaluated and the timings of each method.

\subsection{Master Integrals for N\texorpdfstring{$^4$}{4}LO Higgs Production}
\label{subsec:app-higgs}
Higher-order QCD corrections to Higgs boson production in gluon fusion, known at NLO~\cite{Dawson:1990zj,Djouadi:1991tka,Spira:1995rr}, NNLO~\cite{Harlander:2002wh,Anastasiou:2002yz,Ravindran:2003um} and N$^3$LO~\cite{Anastasiou:2014lda,Anastasiou:2015vya,Anastasiou:2016cez,Mistlberger:2018etf}, are essential for precision studies of the Higgs boson couplings at the LHC. MB integrals have been used in several computations at N$^3$LO~\cite{Anastasiou:2013srw,Anastasiou:2013mca,Dulat:2014mda,Anastasiou:2015yha,Duhr:2022cob}, and they appear again in the corrections at N$^4$LO. We take one of the master integrals of this calculation~\cite{Banik:2026zsf}, a \textit{seven-fold} MB integral that still depends on one variable of the soft phase space, $u$, with $0<u<1$,
\begin{align}
I(u,\epsilon)
={}&
\frac{e^{2\gamma_E\epsilon}\,\Gamma(4-4\epsilon)\,\Gamma(-4\epsilon)^2\,\Gamma(-\epsilon)^2}
     {\Gamma(1-\epsilon)^3\,\Gamma(-8\epsilon)\,\Gamma(-2\epsilon)^2}
\int\frac{\mathrm d^7\mathbf z}{(2\pi i)^7}
\nonumber\\
&\times
u^{z_1+z_2-\epsilon}(1-u)^{z_3+z_4-\epsilon}\,
\frac{\Gamma(z_6-2\epsilon)\,\Gamma(z_7-2\epsilon)}{\Gamma(z_6+z_7-6\epsilon)\,\Gamma(z_7-z_5-3\epsilon)}
\nonumber\\
&\times
\Gamma(-z_1)\Gamma(-z_2)\Gamma(-z_3)\Gamma(-z_4)\Gamma(-z_5)
\nonumber\\
&\times
\Gamma(-z_6)\Gamma(1+z_6)\,\Gamma(-z_7)\Gamma(1+z_7)
\nonumber\\
&\times
\Gamma(-1-z_1-z_4-z_5+z_7-4\epsilon)
\nonumber\\
&\times
\Gamma(-z_2-z_3-z_5+z_6+z_7-4\epsilon)
\nonumber\\
&\times
\Gamma(1+z_1+z_4+\epsilon)\,\Gamma(1+z_1+z_3+z_5+\epsilon)
\nonumber\\
&\times
\Gamma(z_2+z_3-z_6+\epsilon)\,\Gamma(z_2+z_4+z_5-z_7+\epsilon)\,.
\label{eq:higgsIu}
\end{align}
Since
\begin{equation}
\int_0^1 u^{z_1+z_2-\epsilon}(1-u)^{z_3+z_4-\epsilon}\,\mathrm du
=\frac{\Gamma(1+z_1+z_2-\epsilon)\,\Gamma(1+z_3+z_4-\epsilon)}{\Gamma(2+z_1+z_2+z_3+z_4-2\epsilon)}\,,
\end{equation}
the integral over $u$ is again a seven-fold MB integral, $I(\epsilon)$, which our package can also evaluate. For the differential integral, the methods \texttt{SymbolicSum}, \texttt{ExpandInt} and \texttt{Subtraction} all give
\begin{align}
I(u,\epsilon)
={}&
\frac{3}{u\,\epsilon^6}
-\frac{22+12\ln u}{u\,\epsilon^5}
\nonumber\\
&+\frac{1}{u\,\epsilon^4}\Big(48-\frac{7\pi^2}{2}+12\,G(0,1;u)+88\ln u+24\ln^2u
\nonumber\\
&\qquad\qquad
-6\ln(1-u)\ln u-6\ln^2(1-u)\Big)
+\mathcal O(\epsilon^{-3})\,.
\label{eq:higgsIuval}
\end{align}
 The factor $1/u$ reflects the singular behaviour as $u\to0$, which gives rise to an additional pole of the inclusive integral $I(\epsilon)$. The \texttt{ExpandInt} and \texttt{Subtraction} methods also evaluate the coefficient of $\epsilon^{-3}$, of weight up to three, whereas the \texttt{SymbolicSum} method does not evaluate it.

\begin{table}[!htb]
\centering
\small
\begin{tabular}{@{}l rr@{}}
\toprule
& $I(u,\epsilon)$, \eeqref{eq:higgsIu} & $I(\epsilon)=\int_0^1 I(u,\epsilon)\,\mathrm du$\\
Method & $\epsilon^{-6}\ldots\epsilon^{-4}$ & $\epsilon^{-7}\ldots\epsilon^{-4}$\\
\midrule
\texttt{SymbolicSum} & 141\,s & 296\,s\\
\texttt{ExpandInt} & 83\,s & 216\,s\\
\texttt{Subtraction} & 506\,s & 668\,s\\
\bottomrule
\end{tabular}
\caption{Wall-clock times of \cmd{MBEvaluate[]} for the seven-fold integral of N$^4$LO Higgs boson production, differential and inclusive up to $\epsilon^{-4}$.}
\label{tab:higgs}
\end{table}

\hspace{1cm} Table~\ref{tab:higgs} compares the three methods through $\epsilon^{-4}$, the highest order that all three of them reach. For both integrals, \texttt{ExpandInt} is the fastest, followed by \texttt{SymbolicSum}, while \texttt{Subtraction} is slower, since it keeps $\epsilon$ symbolic in every MB integral produced by the analytic continuation of the seven-fold representation. On the other hand, the integration methods reach one order further, $\epsilon^{-3}$, for both integrals. For the one-fold integral of Section~\ref{sec:example}, by contrast, the \texttt{SymbolicSum} method is the fastest, whereas the \texttt{Subtraction} method reaches $\epsilon^5$. The methods are therefore complementary, and the default setting \cmd{Method -> Automatic} combines their advantages, since it passes to each method only the orders that the preceding ones did not evaluate. For $I(u,\epsilon)$, for instance, the \texttt{SymbolicSum} method then evaluates the first three orders and the \texttt{ExpandInt} method the coefficient of $\epsilon^{-3}$.

\hspace{1cm} We have also verified that \texttt{MBAnalytica} reproduces the known Laurent expansions of several other master integrals that contribute to the N$^4$LO QCD corrections to Higgs boson production in gluon fusion, with up to eight MB integrations, both inclusive and differential in $u$.

\subsection{Cosmological Correlators}
\label{subsec:app-cosmo}

Our last application is to cosmology. Cosmological correlators and the coefficients of the wavefunction of the Universe, which play a central role in the cosmological bootstrap programme~\cite{Arkani-Hamed:2018kmz,Baumann:2022jpr}, encode the statistics of the primordial fluctuations generated during inflation. At tree level, they are integrals of products of bulk-to-boundary and bulk-to-bulk propagators over the times of the interaction vertices. For conformally coupled fields~\cite{Arkani-Hamed:2017fdk,Hillman:2019wgh,Arkani-Hamed:2023bsv,Arkani-Hamed:2023kig} and in expansions around particular values of the masses~\cite{Gasparotto:2024bku}, these integrals evaluate to MPLs of the external energies. Since the mode functions of scalar fields in de Sitter space are Bessel functions, these time integrals can be written as MB integrals. For a tree graph with vertices $v$ and lines $l$, we consider the time integral
\begin{align}
T(\mathbf x,\mathbf y)
=
\int_0^\infty\prod_{v}\mathrm dt_v\,t_v^{\,r_v-1}\,e^{-x_vt_v}
\prod_{l}K_{\nu_l}\big(y_l\,t_l^{>}\big)\,I_{\nu_l}\big(y_l\,t_l^{<}\big),
\label{eq:cosmoT}
\end{align}
where $x_v$ is the energy entering at the vertex $v$, $y_l$ is the energy of the line $l$, $t_l^{>}$ and $t_l^{<}$ are the larger and the smaller of the two times at its ends, and the exponents $r_v$ and the Bessel orders $\nu_l$ are fixed by the fields and by their interactions. The command \cmd{CosmoTreeMB[]} of Appendix~\ref{app:CosmoTreeMB} divides the integration domain according to the ordering of the two times on each line, which we call the \textit{orientations} of the graph. It then replaces each product of Bessel functions by its Poisson integrals~\cite[Eqs.~10.32.2 and 10.32.8]{NIST:DLMF}, rescales the times along the tree and splits the exponentials of sums of energies with MB integrations, after which the integrals over the times and over the auxiliary variables are Beta functions. The result is, for each orientation, a balanced MB integral in ratios of the energies together with a prefactor, and $T$ is the sum over the orientations of the prefactors times the values of these integrals, each of which is passed to \cmd{MBEvaluate[]} as it stands.

\hspace{1cm} For conformally coupled scalars with cubic interactions in a power-law FRW cosmology, with the scale factor $a(\eta)\propto(-\eta)^{-1-\epsilon}$ in conformal time, so that $\epsilon=0$ is de Sitter space, the wavefunction coefficients follow from those of flat space by an integral over the vertex energies~\cite{Arkani-Hamed:2017fdk,Arkani-Hamed:2023bsv,Arkani-Hamed:2023kig},
\begin{align}
\psi(\mathbf X,\mathbf Y)
=
\int_0^\infty\prod_{v=1}^{n}\mathrm dx_v\,x_v^{\epsilon}\;\psi_{\text{flat}}(\mathbf X+\mathbf x,\mathbf Y)
=
\Gamma(1+\epsilon)^n\,T(\mathbf X,\mathbf Y),
\label{eq:frwpsi}
\end{align}
where $n$ is the number of vertices and $T$ is the integral~\eqref{eq:cosmoT} with $r_v=\deg_v/2-\epsilon$, $\deg_v$ being the number of lines at the vertex $v$, and $\nu_l=1/2$, since the flat-space bulk-to-bulk propagator of a conformally coupled scalar is $\sqrt{t\,t'}\,K_{1/2}(Y\max(t,t'))\,I_{1/2}(Y\min(t,t'))$ in Euclidean times. For the two-site chain, with $\psi_{\text{flat}}=1/[(X_1+X_2)(X_1+Y)(X_2+Y)]$, the expansion of $T$ through $\epsilon^4$ is obtained with
\begin{lstlisting}[language=Mathematica,literate={->}{{$\to$}}1 {\\[Epsilon]}{{$\epsilon$}}1]
In[]:=  T2 = CosmoTreeMB[{{1, 2}}, {1/2 - \[Epsilon], 1/2 - \[Epsilon]}, {1/2},
          "Energies" -> {{X1, X2}, {Y}}, "Point" -> {{1, 7/5}, {1/3}}];

In[]:=  T = Sum[b["Prefactor"] (MBEvaluate[b["Integrand"], {\[Epsilon], 4},
          Method -> "Subtraction"] /. b["Variables"]), {b, T2}];
\end{lstlisting}
where the option \cmd{"Point"} specifies a kinematic point, at which each orientation is rewritten such that the kinematic variables of its MB integral are positive. For the first orientation, the integrand is the two-fold MB integral
\begin{align}
\frac{(X_1+Y)^{-1+2\epsilon}\,\Gamma(-z_1)\,\Gamma(1+z_1)\,\Gamma(-z_2)\,\Gamma(1+z_1+z_2-2\epsilon)\,\Gamma(1+z_1+z_2-\epsilon)}
{\Gamma(2+z_1)\,\Gamma(2+z_1+z_2-\epsilon)}\,u_1^{z_1}u_2^{z_2},
\end{align}
with $u_1=2Y/(X_1+Y)$ and $u_2=(X_2-Y)/(X_1+Y)$, and the second orientation follows by the exchange $X_1\leftrightarrow X_2$. The coefficient of $\epsilon^k$ of $T$ is a combination of MPLs of weight up to $k+2$, and the coefficient of $\epsilon^0$ agrees with the dilogarithmic de Sitter result~\cite{Arkani-Hamed:2017fdk,Hillman:2019wgh}, which in the present normalisation reads
\begin{align}
T^{(0)}
=
\frac{1}{2Y}\bigg[\frac{\pi^2}{6}
-\mathrm{Li}_2\Big(\frac{X_1-Y}{X_1+X_2}\Big)
-\mathrm{Li}_2\Big(\frac{X_2-Y}{X_1+X_2}\Big)
-\ln\frac{X_1+Y}{X_1+X_2}\,\ln\frac{X_2+Y}{X_1+X_2}\bigg].
\label{eq:dstwosite}
\end{align}
For the three-site chain, the orientations give four-fold MB integrals. The coefficients of $\psi$ agree with direct numerical integrations of \eeqref{eq:frwpsi}, through $\epsilon^4$ for the two-site chain and through $\epsilon^2$ for the three-site chain. Their symbols contain exactly the letters predicted by \textit{kinematic flow}~\cite{Arkani-Hamed:2023bsv,Arkani-Hamed:2023kig}, namely the five letters $X_1+X_2$, $X_1\pm Y$ and $X_2\pm Y$ of the two-site chain through $\epsilon^3$, the thirteen letters of the three-site chain through $\epsilon^1$, and the $25$ and $33$ letters of the four-site chain and of the four-site star at $\epsilon^0$, which in each case are the sums $\sum_{v\in S}X_v\pm Y_l$ over the connected sets $S$ of vertices, with one energy $Y_l$ for each line that leaves $S$.

\hspace{1cm} For the exchange of a scalar of mass $m^2=(9/4-\nu^2)H^2$, where $H$ denotes the Hubble parameter, between conformally coupled scalars in de Sitter space with the interaction $\phi^2\sigma$, the two-site wavefunction coefficient is, up to normalisation, the integral~\eqref{eq:cosmoT} with $r_1=r_2=1/2$ and a single line of order $\nu$~\cite{Gasparotto:2024bku}, which reduces to the two-site chain above in the conformally coupled limit, $\nu=1/2$, that is $m^2=2H^2$. With $\nu=1/2-\delta$, which enters the Gamma functions linearly and plays the role of the regulator, each orientation gives a three-fold MB integral, since the Poisson integral of a line of order $\nu\neq1/2$ requires one additional MB integration. Both integration methods give the same expansion,
\begin{align}
T\big(1,\tfrac32;\tfrac13\big)
={}&
0.9395098704
+2.465069815\,\delta
+4.525308818\,\delta^2
+\mathcal O(\delta^3),
\label{eq:nearconformal}
\end{align}
in which each coefficient is a combination of MPLs of weight up to four, evaluated here numerically with \texttt{GiNaC}. The coefficient of $\delta^0$ agrees with \eeqref{eq:dstwosite} at this point, and \texttt{SubTropica}~\cite{Giroux:2026tgd}, applied to an independently derived Feynman-parametric form of the same integral, reproduces all three coefficients.

\hspace{1cm} Finally, we consider the bispectrum of the inflaton fluctuations $\phi$ generated by the double exchange of a massive scalar field $\sigma$, with the quadratic mixing $\rho\,a^3\phi'\sigma$ and the cubic coupling $\lambda\,a^3\phi'\sigma^2$ of~\cite{Aoki:2024uyi}, where $a$ is the scale factor and the prime denotes the derivative with respect to conformal time. For a generic mass, the exact result was obtained in~\cite{Aoki:2024uyi} by solving the bootstrap equations of the seed integrals, as a combination of Appell $F_4$ functions and infinite series of hypergeometric functions, which require an analytic continuation in the physical region of the bispectrum. Here, we instead expand the bispectrum around the conformally coupled and massless limits, where its coefficients
are MPLs. For the comparison below, we evaluate the exact result with \texttt{HyperPrecision}~\cite{Banik:2026cfo}, which continues these series analytically.

\hspace{1cm} For the channel in which the cubic vertex carries the momentum $k_2$, while the two mixing vertices carry $k_1$ and $k_3$, the cutting rule of~\cite{McCune:2026vqb} reduces the in-in time integrals to integrals of the form~\eqref{eq:cosmoT}, in which every cut line contributes a factor $K_\nu$ at each of its two vertices,
\begin{align}
A(k_1,k_2,k_3)
={}&
2\,\psi_{KIKI}
+\frac{2}{\pi}\,\big(\sin\pi\nu-1\big)\Big[\Phi_1\,\psi_{K,23}+\Phi_3\,\psi_{K,12}+\frac{2}{\pi}\,\sin(\pi\nu)\,\Phi_1\Phi_3\,\psi_{KK}\Big],
\label{eq:dexA}
\end{align}
where $\nu=(9/4-m^2/H^2)^{1/2}$. Here, $\psi_{KIKI}$ is the integral~\eqref{eq:cosmoT} of the three-vertex chain with $\mathbf r=(\frac12,2,\frac12)$, $\mathbf x=(k_1,k_2,k_3)$ and $\mathbf y=(k_1,k_3)$, and $\psi_{K,23}$ is that of the line between the vertices 2 and 3 with $\mathbf r=(2,\frac12)$ and the additional factor $K_\nu(k_1t_2)$, while $\psi_{K,12}$ follows from it by $k_1\leftrightarrow k_3$. The remaining factors are the single-vertex integrals $\psi_{KK}=\int_0^\infty\mathrm dt\,t\,e^{-k_2t}K_\nu(k_1t)K_\nu(k_3t)$ and $\Phi_i=\int_0^\infty\mathrm dt\,t^{-1/2}e^{-k_it}K_\nu(k_it)=\sqrt{\pi/(2k_i)}\,\Gamma(\frac12+\nu)\,\Gamma(\frac12-\nu)$, which stand for their analytic continuations in $\nu$ where the integrals diverge, as for the light field below. The sum over the three choices of the central momentum gives the normalised shape function
\begin{align}
\frac{S(k_1,k_2,k_3)}{S(k,k,k)}
=
\frac{k_1k_2k_3}{3k^3A(k,k,k)}\,\Big[A(k_2,k_1,k_3)+A(k_1,k_2,k_3)+A(k_1,k_3,k_2)\Big],
\label{eq:dexshape}
\end{align}
in which the second argument of $A$ is always the momentum of the cubic vertex.

\hspace{1cm} With the option \cmd{"KLegs"}, which supplies the factors $K_\nu$ of the cut lines, \cmd{CosmoTreeMB[]} gives nine MB integrals with two to six folds, since each line or factor $K_\nu$ of order $\nu\neq\frac12$ contributes one MB integration. At the triangle $(k_1,k_2,k_3)=(1,\frac9{10},\frac45)$, two of them have the kinematic variable $k_1/k_3=\frac54>1$, and their closed forms are continued analytically to this value. Near the conformally coupled limit, $\nu=\frac12-\delta$, the simple pole of each $\Phi_i$ is cancelled by $\sin\pi\nu-1=-\frac{\pi^2}{2}\delta^2+\mathcal O(\delta^4)$, and by evaluating the nine MB integrals through $\delta^2$ with the \texttt{Subtraction} method, we obtain at this triangle
\begin{align}
A\big(1,\tfrac{9}{10},\tfrac45\big)
={}&
-2.084730439
+4.388314288\,\delta
-9.581223144\,\delta^2
+\mathcal O(\delta^3).
\label{eq:dexnearconformal}
\end{align}

\hspace{1cm} The phenomenologically more interesting case is that of a light field, $m<3H/2$, which gives rise to the shapes of quasi-single-field inflation~\cite{Chen:2009we,Chen:2009zp}, and for which we take $\nu=\frac32-\delta$, that is $m^2/H^2=3\delta-\delta^2$. Then $\Phi_1$, $\Phi_3$ and $\psi_{KK}$ have simple poles at $\delta=0$, which arise from the late-time region of the vertices reached only by cut lines, so that $A$ starts at $\delta^{-3}$. Moreover, near the orders $\nu_0=\frac32,\frac52,\ldots$, the Poisson integral of a Bessel function contains a power whose MB representation admits no straight contours. The option \cmd{"LightSplit"} therefore separates the integer part of its exponent with the binomial theorem, so that each resulting term is a balanced MB integral with straight contours. The \texttt{Subtraction} method then gives at the same triangle
\begin{align}
A\big(1,\tfrac{9}{10},\tfrac45\big)
={}&
-\frac{45}{32\,\delta^3}
-\frac{0.7287342888}{\delta^2}
+\frac{1.922391420}{\delta}
\notag\\
&-3.908766223
+4.720453647\,\delta
+\mathcal O(\delta^2).
\label{eq:dexlight}
\end{align}
The leading coefficient is exactly $-k_2/(k_1^2k_3^2)$, the product of the late-time limits of the three vertices, which gives the local shape expected for light fields, while all subleading coefficients of both expansions are combinations of MPLs of weight up to four. Although these expansions are contained in the exact result of~\cite{Aoki:2024uyi}, to our knowledge their coefficients have not been given in terms of MPLs before. Their closed forms, as functions of $k_1$, $k_2$ and $k_3$, are provided and evaluated in the notebook \texttt{Examples.nb}. Each integral has also been verified independently by a direct numerical integration of its time integrals over Bessel functions at several small values of $\delta$, as summarised in Section~\ref{subsec:app-numerics}.

\begin{figure}[!htb]
    \centering
    \includegraphics[width=0.8\linewidth]{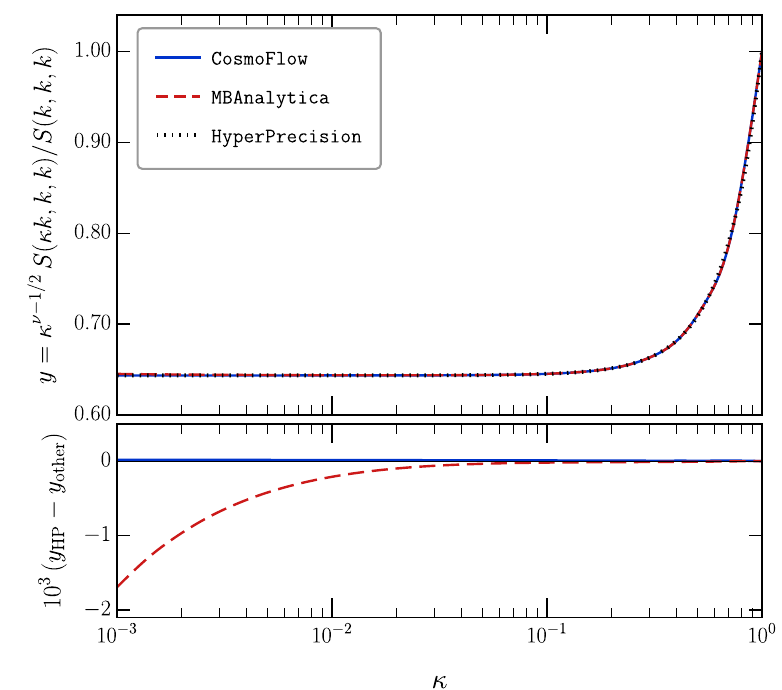}
    \caption{The normalised shape function of the double exchange, \eeqref{eq:dexshape}, multiplied by $\kappa^{\nu-1/2}$, in squeezed configurations $(\kappa k,k,k)$ for a light field with $\delta=\frac1{10}$, obtained from the expansion of \texttt{MBAnalytica} through $\delta^1$, from \texttt{CosmoFlow}~\cite{Werth:2023pfl,Werth:2024aui} and from \texttt{HyperPrecision}~\cite{Banik:2026cfo}, which evaluates the exact result of~\cite{Aoki:2024uyi} numerically. The lower panel shows the differences from the latter.}
    \label{fig:dexshape}
\end{figure}

\hspace{1cm} In Figure~\ref{fig:dexshape}, the shape function~\eqref{eq:dexshape} of a light field with $\delta=\frac1{10}$, that is $m^2=0.29\,H^2$, is compared in squeezed configurations $(\kappa k,k,k)$ with two independent evaluations, the numerical solution of the cosmological flow equations with \texttt{CosmoFlow}~\cite{Werth:2023pfl,Werth:2024aui} at small mixing and the exact result of~\cite{Aoki:2024uyi}, evaluated numerically with \texttt{HyperPrecision}. The three results agree over the full range of squeezed configurations. The small difference that remains in the most squeezed configurations comes from the truncation of the expansion in $\delta$, which effectively expands $\kappa^\delta=e^{\delta\ln\kappa}$, and it decreases when the next order in $\delta$ is included.

\hspace{1cm} For these cosmological integrals, the \texttt{Subtraction} method is the fastest and the only one that reaches the orders quoted above for the FRW chains, in about six and twelve minutes for the two- and three-site chains, while \texttt{ExpandInt} reaches lower orders and the summation of the series does not finish. The double exchange takes about an hour and a quarter near the conformally coupled limit and about three hours for the light field, summed over its integrals, most of which is spent on the orientations of $\psi_{KIKI}$.

\subsection{Numerical Cross-Checks}
\label{subsec:app-numerics}

\begin{table}[!htb]
\centering
\small
\setlength{\tabcolsep}{4.1pt}
\begin{tabular}{@{}l c r r l@{}}
\toprule
Integral & Order & \texttt{MBAnalytica} & Independent & Code\\
\midrule
$\mathrm{Re}\,J(\epsilon)$, \eeqref{eq:exampleIval} & $\epsilon^{5}$ & $-25672.405743846$ & $-25672.40574384\textcolor{red}{5}$ & \texttt{MBintegrate}\\
${}_2F_1(1,\epsilon;1-\epsilon;\frac13)$, \eeqref{eq:2F1val} & $\epsilon^{5}$ & $0.708574117913$ & $0.708574117913$ & \texttt{HypExp}\\
$T_3(-\frac15,-\frac17,-\frac19)$, \eeqref{eq:T13} & $\epsilon^{3}$ & $0.461658261832$ & $0.461658261832$ & \texttt{MultiHypExp}\\
$I_{11}$, two massless & $\epsilon^{1}$ & $-13.541015493821$ & $-13.541015493821$ & \texttt{MBintegrate}\\
$I_{111}$, one massive & $\epsilon^{0}$ & $-26.864409653813$ & $-26.864409653813$ & \texttt{MBintegrate}\\
$I(\epsilon)$ & $\epsilon^{-3}$ & $98.819214495$ & $98.8192\textcolor{red}{0}(9)$ & \texttt{MBintegrate}\\
$I(\frac13,\epsilon)$ & $\epsilon^{-3}$ & $-931.785774780$ & $-931.7858(8)$ & \texttt{MBintegrate}\\
FRW, two-site chain, $\psi$ & $\epsilon^{4}$ & $43.505003116447$ & $43.505003116447$ & \texttt{SubTropica}\\
FRW, three-site chain, $\psi$ & $\epsilon^{2}$ & $2.795738078936$ & $2.795738078936$ & \texttt{SubTropica}\\
Exchange, $\nu=\frac12-\delta$, $T$ & $\delta^{2}$ & $4.525308818466$ & $4.525308818466$ & \texttt{SubTropica}\\
Double exchange, $\nu=\frac12-\delta$, $A$ & $\delta^{2}$ & $-9.581223143570$ & $-9.58122(1)$ & \texttt{NIntegrate}\\
Double exchange, $\nu=\frac32-\delta$, $A$ & $\delta^{1}$ & $4.720453646875$ & $4.720453\textcolor{red}{5}(2)$ & \texttt{NIntegrate}\\
\bottomrule
\end{tabular}
\caption{Numerical cross-checks of the highest-order coefficients obtained with \cmd{MBEvaluate[]} against independent codes. The digits in parentheses denote error estimates, and the digits in red differ from the \texttt{MBAnalytica} value.}
\label{tab:numerics}
\end{table}

To verify the results independently, we evaluate the coefficients obtained with \cmd{MBEvaluate[]} numerically with \texttt{GiNaC} and compare them with independent codes, as listed in Table~\ref{tab:numerics} for the highest order of each integral. For the hypergeometric functions, we compare with \texttt{HypExp}, \texttt{MultiHypExp} and the series themselves. For the MB integrals of Sections~\ref{sec:example}, \ref{subsec:app-angular} and~\ref{subsec:app-higgs}, we use the routine \texttt{MBintegrate} of \texttt{MB}~\cite{Czakon:2005rk}, which integrates the MB representations numerically, with \texttt{CUBA}~\cite{Hahn:2004fe} for multifold integrals, and shares only their analytic continuation with \texttt{MBAnalytica}. For the FRW chains and the exchange near the conformally coupled limit, \texttt{SubTropica}~\cite{Giroux:2026tgd}, which shares only the integrator \texttt{HyperFLINT} with \texttt{MBAnalytica}, evaluates independently derived parametric representations. For the double exchange, we integrate the time integrals over Bessel functions numerically at several small values of $\delta$ and fit the coefficients of the expansion.

\hspace{1cm} The kinematic points are those of the examples above, with $u=\frac13$ for the integral of Higgs boson production, $(X_1,X_2,X_3;Y_1,Y_2)=(1,\frac75,\frac65;\frac13,\frac14)$ for the three-site chain and the triangle $(k_1,k_2,k_3)=(1,\frac9{10},\frac45)$ for the double exchange. All coefficients agree with the independent values within the accuracy of the latter.

\FloatBarrier
\section{Summary and Discussion}\label{sec:Conclusion}

MB integrals arise in many areas of physics, from multi-loop, multi-scale Feynman integrals and angular phase-space integrals to cosmological correlators. Despite their widespread appearance, their analytic evaluation in terms of MPLs has so far required dedicated work for each integral. In this paper, we have presented \texttt{MBAnalytica}, a publicly available \textsc{Mathematica} package that automates this evaluation. Given the integrand of an MB representation, the command \cmd{MBEvaluate[]} computes the coefficients of its Laurent expansion up to a requested order with three methods. The methods \texttt{ExpandInt} and \texttt{Subtraction} integrate Euler-type integrals over the unit hypercube in terms of MPLs, the former after the expansion in $\epsilon$ and the latter after subtracting the singularities on the boundary of the integration region, while \texttt{SymbolicSum} sums the series of residues using symbolic summation tools. Since the methods rely on different conditions, namely linear reducibility and summability, they provide independent cross-checks wherever two or more of them apply. Each coefficient is either evaluated exactly or omitted from the result with a warning, and no coefficient is approximated numerically. The package is accompanied by the notebook \texttt{Examples.nb}, which illustrates its usage and contains the examples of each application discussed in this paper.

\hspace{1cm} We have tested the package on hypergeometric functions of one, two and three variables, as discussed in Section~\ref{subsec:app-hyp}, and it reproduces their expansions through the orders of \texttt{HypExp} and \texttt{MultiHypExp}, except for those of the Appell function $F_4$. For functions with three variables, it takes minutes, whereas the example notebooks for \texttt{MultiHypExp}, which we did not rerun for these functions, record hours of CPU time. It also reproduces, at the orders listed in Table~\ref{tab:angular}, the published expansions of angular phase-space integrals with up to seven MB integrations and seven kinematic variables, and it evaluates a seven-fold master integral of Higgs boson production at N$^4$LO, for which the integration methods reach one order further than the summation method. In all cases considered, the results agree with existing public codes and with independent numerical evaluations, as summarised in Section~\ref{subsec:app-numerics}.

\hspace{1cm} Beyond these tests, we have also illustrated the applicability of \texttt{MBAnalytica} to cosmological correlators in Section~\ref{subsec:app-cosmo}. With the command \cmd{CosmoTreeMB[]}, the package reproduces the wavefunction coefficients of conformally coupled scalars in power-law FRW cosmologies, and their symbols contain exactly the letters predicted by kinematic flow at the orders we have checked. It also evaluates the exchange of a massive scalar in de Sitter space near the conformally coupled limit through $\delta^2$, in agreement with \texttt{SubTropica}. Combined with a cutting rule for in-in correlators, it yields the bispectrum of the double exchange of a massive scalar field through $\delta^2$ near the conformally coupled limit and through $\delta^1$ near the massless limit, in terms of MPLs of weight up to four, in agreement with direct numerical integrations and, near the massless limit, with \texttt{CosmoFlow} and with the exact result evaluated with \texttt{HyperPrecision}. In addition,
it has been applied to the triple exchange~\cite{Ahmed:2026qtc} and to the trispectrum~\cite{Ahmed:2026zuy}
of quasi-single-field inflation.

\hspace{1cm} While the present implementation already covers a broad class of examples, it is restricted to balanced integrals, as they appear in Feynman integral calculations, and to integrands whose Euler-type or series representations are within the reach of the integration and summation tools. There are therefore several directions in which \texttt{MBAnalytica} can be improved, in particular to extend the class of integrals and kinematic configurations it can handle. We outline some of these directions below and leave them for future work.

\begin{enumerate}
    \item Values of the kinematic variables beyond the convergence region of the series of the MB representation are reached by the analytic continuation of the MPLs, as for the two integrals with $k_1/k_3=5/4$ in Section~\ref{subsec:app-cosmo}, wherever all bases of the integral remain positive. For negative bases, the \texttt{SymbolicSum} method continues the closed form along the phase of each negative base and checks it against the contour integral, whereas \texttt{ExpandInt} and \texttt{Subtraction} do not evaluate such orders. Extending this analytic continuation to the results of all three methods would allow \texttt{MBAnalytica} to handle a broader range of physical applications.

    \item The expansions of the Appell function $F_4$ of Section~\ref{subsec:app-hyp} and the higher orders of the four-denominator angular integrals of Section~\ref{subsec:app-angular} contain square roots of polynomials in several kinematic variables. An automatic rationalisation of such square roots~\cite{Besier:2018jen,Besier:2019kco}, or more generally an automatic treatment of algebraic letters, would give access to these coefficients and to the other higher orders of the angular integrals.

    \item For cosmological correlators, the exchange of fields of generic mass leads to functions beyond MPLs. The MB representations constructed by \cmd{CosmoTreeMB[]} remain valid in this case, and their evaluation in a suitable class of functions, as well as an automatic implementation of the cutting rule for the in-in correlators of arbitrary tree graphs, are natural next steps.

    \item Finally, an interface to the packages \texttt{AMBRE}~\cite{Gluza:2007rt} and \texttt{MBcreate}~\cite{Belitsky:2022gba}, which derive MB representations of Feynman integrals automatically, would provide a fully automated chain from a Feynman integral to its analytic result.
\end{enumerate}

Given the widespread appearance of MB integrals in perturbative quantum field theory and beyond, and the range of examples covered by the present implementation, we expect \texttt{MBAnalytica} to be a useful tool for the broader scientific community.

\paragraph{Acknowledgments:}
The work of TA is supported by the Deutsche Forschungsgemeinschaft (DFG) through Research Unit FOR2926, \textit{Next Generation Perturbative QCD for Hadron Structure: Preparing for the Electron-Ion Collider}, project number 409651613. The work of SMH is supported by the Academic Research Sabbatical Program (ARSP) of the University of Regensburg. SB gratefully acknowledges the financial support of the Swiss National Science Foundation Project No.\ P500-2\_235325 and of the US Department of Energy under contract DE-AC02-76SF00515. Claude Opus 5.5 and ChatGPT Astra 6.2 were used to debug \texttt{MBAnalytica}, to make it more efficient, and to refine the presentation of the manuscript. The authors checked all AI-assisted changes and take full responsibility for the package and this paper.

\appendix

\section{Additional Function Reference}\label{app:functions}

This appendix collects the calling conventions, return values and default values of the public symbols of \texttt{MBAnalytica} other than \cmd{MBEvaluate[]}, which is documented in Section~\ref{subsec:mbevaluate}. One can also obtain the usage of each symbol by running \texttt{?Symbol} in \textsc{Mathematica}.

\subsection{Checking the Installation with \cmd{MBAnalyticaCheck[]}}\label{app:MBAnalyticaCheck}

\begin{lstlisting}[language=Mathematica]
MBAnalyticaCheck[]
\end{lstlisting}

\paragraph{Description:} Checks which dependencies of \texttt{MBAnalytica} are installed on the machine, and prints the instructions for obtaining each missing dependency and the list of methods that can run.

\paragraph{Return value:} An association with the same information, in which the key \texttt{"Methods"} lists the methods that can run.

\subsection{Cosmological Tree Integrals with \cmd{CosmoTreeMB[]}}\label{app:CosmoTreeMB}

\begin{lstlisting}[language=Mathematica]
CosmoTreeMB[lines, r, nu]
\end{lstlisting}

\paragraph{Description:} Computes the MB representation of the time integral~\eqref{eq:cosmoT} of a tree graph, given as one balanced MB integral for each orientation of its lines.

\paragraph{Arguments:} \texttt{lines} lists the lines of the tree as pairs \texttt{\{v, w\}} of the vertices $1,\ldots,n$, \texttt{r} lists the exponents $r_v$ of the vertices, and \texttt{nu} lists the Bessel orders $\nu_l$ of the lines, where the exponents and the orders may depend linearly on the regulator. An exact half-integer order $\nu_l=q+\frac12$ with an integer $q\neq0$, for which the Poisson representation degenerates, is not accepted, and a regulated order such as $q+\frac12-\delta$ should be used instead. Orders below $-\frac12$ and inexact numbers, such as \texttt{0.5} instead of \texttt{1/2}, are not accepted either.

\paragraph{Return value:} A list of associations, one for each orientation, with the keys \texttt{"Integrand"} (the MB integrand, to be passed to \cmd{MBEvaluate[]}), \texttt{"Variables"} (the kinematic variables of the MB integral in terms of the energies), \texttt{"Prefactor"} and \texttt{"Later"} (the vertex of each line with the larger time), together with further keys that record the rewriting of the orientation. The integral~\eqref{eq:cosmoT} is the sum over the orientations of the prefactor times the value of the MB integral, in which the variables are replaced by the energies.

\paragraph{Options:}
\begin{itemize}
    \item \cmd{"Energies"} names the energies as \texttt{\{\{x1, ..., xn\}, \{y1, ..., yL\}\}}, for the vertices and the lines. The default value \texttt{Automatic} uses the symbols \texttt{x1}, \ldots, \texttt{y1}, \ldots.

    \item \cmd{"Point"} gives numerical values of the energies in the same form, followed by the list of the energies of the option \cmd{"KLegs"}, which are otherwise taken from that option. The default value \texttt{Automatic} takes the energies of the option \cmd{"Energies"}, which must then be numerical. A numerical point is required, since for each orientation the integrand is rewritten such that its kinematic variables are positive at this point.

    \item \cmd{"PushChoice"} \texttt{->} \texttt{n} selects the \texttt{n}-th of these rewritings of an orientation, ordered by the number of energies that they move along its lines. The default value is 1, and another rewriting can be tried when the MB integral of the first one cannot be evaluated.

    \item \cmd{"VariableName"} names the kinematic variables of the MB integrals, \texttt{u1}, \texttt{u2}, \ldots\ for the default value \texttt{"u"}. Symbols that already have a value in the session, or names that would clash with other variables of the result, are not used, and the package issues a warning.

    \item \cmd{"KLegs"} adds factors $K_\nu(k\,t_v)$ at the vertices, given as \texttt{\{\{v, k, nu\}, ...\}}, as they appear in the time integrals of in-in correlators. The default value is \texttt{\{\}}.

    \item \cmd{"Orientations"} selects the orientations, each given by the list of the vertices with the larger time on each line. The default value \texttt{All} returns all of them.

    \item \cmd{"LightSplit"} \texttt{->} \texttt{True} writes the power $(2+v)^{\nu-1/2}$ in the Poisson integral of every line and every factor of \cmd{"KLegs"} whose order at vanishing regulator is $\nu_0=\frac32,\frac52,\ldots$, that is, $\nu_0-\frac12$ a positive integer, as a binomial sum over the integer part of its exponent before the MB representation is applied. Each term is returned as a separate association, identified by its key \texttt{"Term"}, and the option \cmd{"Terms"}, with the default value \texttt{All}, selects some of them. The default value \texttt{False} of \cmd{"LightSplit"} leaves the powers unchanged.
\end{itemize}

\subsection{Global Variables}\label{app:globals}

The following global variables control the resources and the folders used by \texttt{MBAnalytica}.
\begin{itemize}
    \item \cmd{\$KernelLaunch} sets the number of parallel subkernels. By default, at most four subkernels are launched, limited by the number of cores and by the free memory. This number can be overridden by assigning a value to \cmd{\$KernelLaunch} before the first evaluation, for example \texttt{\$KernelLaunch = 8}.

    \item \cmd{\$MBAnalyticaCacheDirectory} is the folder of the caches and logs, in which the evaluated terms are stored, so that later evaluations can reuse them. The default value is \texttt{\$UserBaseDirectory/ApplicationData/MBAnalytica}.

    \item \cmd{\$MBAnalyticaRISCPath} is the folder that contains \texttt{HarmonicSums}, \texttt{Sigma} and \texttt{EvaluateMultiSums}, if they are not already on \texttt{\$Path}. The command \texttt{make install RISC=/path/to/RISC} stores it for all later sessions.

    \item \cmd{\$MBAnalyticaMethods} lists the methods that can run on the machine, among \texttt{"SymbolicSum"}, \texttt{"ExpandInt"} and \texttt{"Subtraction"}.

    \item \cmd{\$MBAnalyticaVersion} and \cmd{\$MBAnalyticaDirectory} give the version of the package and the folder from which it was loaded.
\end{itemize}

\printbibliography

\end{document}